\documentclass[fleqn,usenatbib]{mnras}

\usepackage[T1]{fontenc}
\usepackage{ae,aecompl}
\usepackage{newtxtext,newtxmath}

\DeclareRobustCommand{\VAN}[3]{#2}
\let\VANthebibliography\thebibliography
\def\thebibliography{\DeclareRobustCommand{\VAN}[3]{##3}\VANthebibliography}

\usepackage{graphicx}	
\usepackage{amsmath}	
\usepackage{amsfonts}	
\usepackage[dvipsnames]{xcolor} 
\usepackage[labelfont=bf]{subcaption} 
\usepackage[flushleft]{threeparttable}
\usepackage{hyperref}
\usepackage{enumerate}
\usepackage{siunitx}
\usepackage{comment}
\usepackage{bm}

\newcommand{\simcode}[0]{{\textsc{21cmSPACE}}}

\title[SPH in a bubbly Universe]{Soft-photon heating in a bubbly Universe: impact of phenomenological radio excess on 21-cm observables}
\author[Dhandha et al.]
{Jiten Dhandha,$^{1,2,3}$\thanks{E-mail: \href{mailto:jiten.dhandha@ipmu.jp}{jiten.dhandha@ipmu.jp}}
Sidharth Chambocheri Veetil,$^{2,4}$
Bryce Cyr,$^{5}$
Anastasia Fialkov$^{2,3}$\thanks{E-mail: \href{mailto:afialkov@ast.cam.ac.uk}{afialkov@ast.cam.ac.uk}}
\\
$^{1}$Kavli Institute for the Physics and Mathematics of the Universe (WPI), UTIAS, The University of Tokyo, Kashiwa, Chiba 277-8583, Japan \\
$^{2}$Institute of Astronomy, University of Cambridge, Madingley Road, Cambridge CB30HA, UK\\
$^{3}$Kavli Institute for Cosmology, Madingley Road, Cambridge CB30HA, UK\\
$^{4}$Department of Physics, University of Oxford, Parks Road, Oxford OX1 3PU, UK\\
$^5$Center for Theoretical Physics - A Leinweber Institute, Massachusetts Institute of Technology, Cambridge, MA 02139, USA
}

\date{Accepted XXX. Received YYY; in original form ZZZ}

\pubyear{2025}

\begin{document}
\label{firstpage}
\pagerange{\pageref{firstpage}--\pageref{lastpage}}
\maketitle

\begin{abstract}
The tentative EDGES detection of a deep 21-cm absorption trough at $z\approx17$ has motivated models of bright early radio backgrounds from conventional and exotic sources. While such backgrounds deepen the absorption signal, it was shown recently that their low-frequency photons can also heat the intergalactic medium (IGM) via free-free absorption, suppressing the 21-cm signal. We implement this soft-photon heating (SPH) in the 3D semi-numerical code \simcode{}, for a phenomenological radio background with amplitude $A_\text{rad}$ and low-frequency cutoff $\nu_\text{inj,min}$, injected at $z_\text{inj}=50$. We improve upon previous one-phase treatments of the IGM by distinguishing fully ionized HII bubbles, which act as sinks for low-frequency photons, from the mostly neutral IGM, which is heated by SPH and produces the 21-cm signal. We show that this more realistic treatment weakens the effect of SPH: For our fiducial model ($A_\text{rad}=0.1$, corresponding to $\sim50\%$ of present-day excess, and $\nu_\text{inj,min}=\SI{1}{MHz}$), SPH suppresses the global absorption trough by $\sim 60\%$ and the power spectrum peaks at $k \approx 0.35\,h\,\mathrm{Mpc^{-1}}$ by $\sim 80\%$, compared to $97\%$ and $\gtrsim 99\%$ for a one-phase IGM. Since most of the heating occurs at $z\gtrsim 20$, before astrophysical sources matter, the suppression remains $\sim 50\%$ even for X-ray efficiencies 100 times our fiducial value. It depends strongly on the cutoff, however, ranging from $<0.5\%$ for $\nu_\text{inj,min}=\SI{100}{MHz}$ to $86\%$ for $\SI{1}{kHz}$, as photons below $\sim\SI{1}{MHz}$ are promptly absorbed. SPH can therefore be significant for synchrotron-like backgrounds that extend to high redshifts, and must be included in 21-cm analyses with such strong radio excesses.
\end{abstract}



\section{Introduction}
\label{SEC:intro}

The Cosmic Dawn and the Epoch of Reionization (EoR) remain important observational and theoretical frontiers for our understanding of the early Universe. The cosmic 21-cm signal from neutral hydrogen is a promising probe of these early epochs, made visible against the Cosmic Microwave Background (CMB) through the UV radiation from the first stars and galaxies (\citealt{1959ApJ...129..536F,1979MNRAS.188..791H,1997ApJ...475..429M}; see \citealt{2006PhR...433..181F,2019cosm.book.....M} for a review). A number of experiments are currently underway to detect this signal, targeting both the sky-averaged global quantity such as EDGES \citep{2018Natur.555...67B}, SARAS \citep{2022NatAs...6..607S} and REACH \citep{2022NatAs...6.1332D}; as well as its spatial fluctuations through interferometry, such as HERA \citep{2023ApJ...945..124H}, LOFAR \citep{2025A&A...698A.186M}, MWA \citep{2025ApJ...989...57N} and NenuFAR \citep{2025MNRAS.542.2785M}\footnote{See \href{https://github.com/JitenDhandha/21cmExperiments}{github.com/JitenDhandha/21cmExperiments} for a comprehensive list of 21-cm experiments.}.

In 2018, the EDGES collaboration reported the detection of a flattened absorption feature with a depth of $-\SI{500}{mK}$ at $\nu_\text{obs} \sim \SI{78}{MHz}$ \citep[corresponding to $z\sim17$;][]{2018Natur.555...67B}. Although this detection remains tentative\footnote{For example, see \citet{2018Natur.564E..32H,2019ApJ...880...26S,2019ApJ...874..153B,2020MNRAS.492...22S} for discussions on instrumental systematics, and \citet{2022NatAs...6..607S} for a non-detection by the SARAS\,3 collaboration.}, it has generated much interest in modelling a bright radio background in the early Universe, since only a small fraction of the excess radio background observed by ARCADE\,2 \citep{2011ApJ...734....5F} and LWA\,1 \citep{2018ApJ...858L...9D} would suffice to explain the signal depth. The source of the radio emissions in these models is either exotic \citep{2018ApJ...858L..17F,2018PhRvD..98j3503Y,2019MNRAS.486.1763F,2024PhRvD.109l1301C}, or astrophysical such as star-forming galaxies \citep{2019MNRAS.483.1980M,2020MNRAS.499.5993R,2025A&A...698A.152C} and active galactic nuclei (AGN) \citep{2018ApJ...868...63E,2020MNRAS.492.6086E,2026PASA...43...37N}.

Recently, \citet{2023MNRAS.523.1908A} and \citet{2024MNRAS.534..738C} have shown that free-free (inverse bremsstrahlung) absorption of low-frequency photons by residual free electrons can significantly heat up the neutral IGM during the Dark Ages and Cosmic Dawn. Such photons are abundant in synchrotron-like radio spectra, which rise steeply towards low frequencies. This effect, referred to as soft-photon heating (SPH), has been largely neglected in previous 21-cm studies, but can significantly suppress the signal, thus affecting any analyses with strong radio excesses. In this work, we implement this SPH mechanism in the semi-numerical simulation code \simcode{} \citep{2012Natur.487...70V,2012MNRAS.424.1335F,2013MNRAS.432.2909F,2014MNRAS.437L..36F,2014Natur.506..197F} and study its impact on the 21-cm signal in the presence of a phenomenological, homogeneous excess radio background injected during the Dark Ages.

We shall start by describing the radio excess model and the physics of SPH in Section~\ref{SEC:theory}, ending the discussion with a caveat on the one-phase treatment of the IGM in the aforementioned soft-photon studies. We then describe the simulation framework in Section~\ref{SEC:simulation}, and the implementation of SPH in a two-phase IGM. We then present our results in Section~\ref{SEC:results}, and conclude in Section~\ref{SEC:conclusion}.

\section{Theory}
\label{SEC:theory}

\subsection{Phenomenological radio excess model}
\label{SUBSEC:phenomenological_model}

A generic radio background of specific intensity $I_\nu(\nu,z)$, at a given rest-frame frequency and redshift, can be described by its Rayleigh--Jeans brightness temperature $T_\text{rad}(\nu,z) \equiv c^2 I_\nu(\nu,z)/(2k_\text{B}\nu^2)$. Although various origins of an excess radio background above the CMB have been proposed in the literature, we adopt a simple phenomenological model in this work that is agnostic to the underlying physical origin of the emission. Following \citet{2019MNRAS.486.1763F}, we assume a power-law spectrum with a fixed amplitude:
\begin{equation}
    T_\text{rad}(\nu,z) = T_\text{CMB}(z)\left[1+A_\text{rad}(1+z)^{B_\text{rad}}\left(\nu/\nu_{21}\right)^{-B_\text{rad}}\right]
    \label{EQN:Arad_model}
\end{equation}
where $T_\text{CMB}(z) = \SI{2.725}{K}(1+z)$ is the CMB temperature at redshift $z$, $A_\text{rad}$ is the amplitude of the excess radio background, and $B_\text{rad}=2.6$ is the spectral index (fixed to a synchrotron-like spectrum). Note that $\nu$ here is the rest-frame frequency and the amplitude is defined with respect to $\nu_{21} = \SI{1420}{MHz}$ as opposed to \citet{2019MNRAS.486.1763F} who use the observed frequency $\nu_\text{obs} = \nu/(1+z)$ in place of $\nu$, and an amplitude with respect to $\nu_\text{obs} = \SI{78}{MHz}$. The two models are physically equivalent, but vary in their definition of the amplitude by $A_\text{rad}^\text{FB19}=(1420/78)^{2.6}A_\text{rad}$.

Since this background does not trace star formation, it is more naturally associated with exotic origins, such as decaying/annihilating dark matter \citep{2018PhLB..785..159F}, dark photons \citep{2018PhRvL.121c1103P}, primordial black holes \citep{2022MNRAS.510.4992M,2022MNRAS.517.2454A}, or super-conducting cosmic strings \citep{2019JCAP...09..009B,2024PhRvD.109l1301C,2024MNRAS.529..519G}.

\subsection{Soft-photon heating}
\label{SUBSEC:SPH}

One of the key assumptions in the modelling of the 21-cm signal, or excess radio backgrounds more generally, is that the radio photons only free-stream and do not interact with their environment beyond their 21-cm exchange with neutral hydrogen. However, the free-free (or inverse bremsstrahlung) absorption of low-frequency photons by the residual free electrons in the intergalactic medium should in principle heat it up, as pointed out by \citet{2023MNRAS.523.1908A} and \citet{2024MNRAS.534..738C}. The identification of this effect emerges naturally from the spectral distortion literature, since the thermalization process and the transfer of energy and particle number between photons and electrons are well studied there \citep{2013MNRAS.434..352C,2015MNRAS.454.4182C}. We shall briefly summarize the physics of the effect in the following subsections.

\subsubsection{Spectral distortion}
\label{SUBSUBSEC:spectral_distortion}

We shall use the following notation for the various dimensionless frequencies: $u_\gamma = h\nu/k_\text{B}T_\text{rad}$, $u_\text{bb} = h\nu/k_\text{B}T_\text{CMB}$, and $u_\text{e} = h\nu/k_\text{B}T_\text{K}$, relative to the radio background (including the CMB contribution), the CMB blackbody, and the kinetic temperature of matter in the IGM $T_\text{K}$ respectively. For a generic radio background, as discussed in the prior section, the photon occupation number is then given by:
\begin{equation}
    n_\gamma(\nu,z) = \dfrac{c^2}{2h\nu^3}I_\nu(\nu,z) = \dfrac{k_\text{B}T_\text{rad}(\nu,z)}{h\nu} = \dfrac{1}{u_\gamma}.
    \label{EQN:occupation_number}
\end{equation}
The deviation of this radio background from the CMB blackbody defines the spectral distortion $\Delta n = n_\gamma - n_\text{bb}$, where $n_\text{bb} = 1/(\text{e}^{u_\text{bb}}-1) \approx 1/u_\text{bb}$ is the Planckian occupation number of CMB photons in the Rayleigh--Jeans limit ($u_\text{bb} \ll 1$, i.e.\ $h\nu \ll k_\text{B}T_\text{CMB}$).

At the redshifts relevant for the 21-cm signal (i.e., after Recombination), Compton scattering becomes quite inefficient at redistributing energy throughout the photon spectrum. Thus, the excess photon occupation number evolves mainly through free-free absorption and the injection of any new photons from astrophysical or cosmological sources:
\begin{equation}
    \dfrac{{\rm d}\Delta n}{{\rm d}z} = \left[-\Gamma_\text{ff}(x_\text{e}, T_\text{K}, \nu)\Delta n + \dot{n}_\text{inj}\right]\dfrac{{\rm d}t}{{\rm d}z}.
    \label{EQN:occupation_number_evolution}
\end{equation}
Here, $\Gamma_\text{ff}$ is the free-free absorption rate\footnote{The bremsstrahlung emission coefficient $\Lambda_\text{BR}$ used in \citet{2024MNRAS.534..738C} is related to the absorption rate as $\Gamma_\text{ff} = c \sigma_\text{T} n_\text{e} \Lambda_\text{BR}(1-\text{e}^{-u_\text{e}})/u_\text{e}^3$.}, and $\dot{n}_\text{inj}$ is the injection rate of new photons per unit time. Note that the derivative is taken along the photon path, i.e. at fixed comoving frequency $\nu/(1+z)$. For a free-streaming background, the photon occupation number is conserved, and the only effect of cosmological expansion is to redshift the rest-frame frequency at which $\Gamma_\text{ff}$ is evaluated.

Compared with the full photon evolution equation of \citet[][see their equations 7--9]{2024MNRAS.534..738C}, we have ignored two additional terms in Equation~\ref{EQN:occupation_number_evolution}: (i) free-free exchange with the CMB itself when $T_\mathrm{K} \neq T_\mathrm{CMB}$, which heats the gas for $T_\mathrm{K} < T_\mathrm{CMB}$ and cools it otherwise. This is the same mechanism as SPH but negligible, since at the low frequencies where free-free absorption is effective, the excess radio temperature far exceeds $|T_\text{K}-T_\mathrm{CMB}|$. SPH is therefore not specific to radio excesses: it also exists in the presence of CMB alone, but only weakly since the Rayleigh-Jeans tail of the CMB holds little energy; (ii) Compton scattering of the CMB photons by free electrons when $T_\text{K} \neq T_\text{CMB}$, which generates a $y$-type distortion. The energy exchange through this process is usually accounted for as a Compton heating term in the evolution of $T_\text{K}$ (as in Equation~\ref{EQN:TK_evolution}), so we do not lose much generality in ignoring its negligible effect on the distortion (especially at low frequencies).

\subsubsection{Absorption and heating rate}
\label{SUBSUBSEC:heating_rate}
The net free-free absorption rate $\Gamma_\text{ff}$ is a function of the free electron fraction $x_\text{e}$, the kinetic temperature of the IGM $T_\text{K}$, and the rest-frame frequency $\nu$:
\begin{align}
\Gamma_\text{ff}(x_\text{e}, T_\text{K}, \nu)
&= \frac{(2\pi)^2}{\sqrt{6\pi}}\alpha_\text{em}
\left(c\sigma_\text{T}\,n_\text{e}\right)
(\bar\lambda_\text{C}^3 n_\text{p})
\theta_\text{e}^{-7/2}\,
\frac{1-e^{-u_\text{e}}}{u_\text{e}^3}\,
g_\text{ff}(\nu,T_\text{K}) \nonumber \\
&\approx \SI{5.31\times 10^{8}}{s^{-1}}
\left(\frac{T_\text{K}}{\si{K}}\right)^{-3/2}
\left(\frac{n_\text{e}n_\text{p}}{\si{cm^{-6}}}\right)
\left(\frac{\nu}{\si{Hz}}\right)^{-2}
g_\text{ff}(\nu,T_\text{K}).
\label{EQN:gamma_ff}
\end{align}
To elucidate the above equation, we provide the physical interpretation of each of its factors. It is best understood as a three-body interaction where $\alpha_\text{em}\approx 1/137$ is the fine structure constant accounting for the coupling cost of absorbing a photon during a Coulomb encounter. The second term $\left(c\sigma_\text{T}\,n_\text{e}\right)$ is the Thomson scattering rate, with $\sigma_\text{T}$ being the scattering cross-section, that accounts for how often a photon encounters an electron. The third term $(\bar\lambda_\text{C}^3 n_\text{p})$ is the proton density in units of the electron's reduced Compton volume, and supplies the third body: an electron can only absorb a photon while being deflected by an ion. The rate thus scales as $n_\text{e}n_\text{p}$, where $n_\text{e}$ and $n_\text{p}$ are proper number densities of free electrons and protons, with $n_\text{e}=n_\text{p}=x_\text{e}n_\text{H}$ in the neutral IGM. Note that there is an implicit $z$-dependence in Equation~\ref{EQN:gamma_ff} through $n_
\text{H}$. The term $\theta_\text{e} = k_\text{B}T_\text{K}/m_\text{e}c^2$ is the dimensionless electron temperature and $\theta_\text{e}^{-7/2}$ reflects how long each electron spends near a proton. Slower electrons (i.e. with lower $T_\text{K}$) are deflected more strongly and absorb more efficiently. The next term $(1-e^{-u_\text{e}})/u_\text{e}^3$ gives the frequency dependence, with $1-e^{-u_\text{e}} \approx u_\text{e}$ (in the Rayleigh-Jeans limit, $u_\text{e} \ll 1$) correcting for stimulated emission. Finally, the Gaunt factor $g_\text{ff}$ is the Coulomb logarithm over contributing impact parameters (and is slow-varying of order-unity)\footnote{We employ the Gaunt factor fit provided by \citet{2011piim.book.....D}: ${g_\text{ff}(\nu,T_\text{K}) = 1 + \ln\left[1 + \exp\left(\sqrt{3}/\pi\left[\ln\left(2.25/u_\text{e}\right) + 0.5\ln\left(\theta_\text{e}\right)\right] + 1.425\right)\right]}$.}. Taken together, free-free interaction rate is $\propto x_\text{e}^2\,T_\text{K}^{-3/2}\,\nu^{-2}$ at a given redshift, and is most efficient at low frequencies and high free electron fractions.

Equation~\ref{EQN:occupation_number_evolution} is further simplified for an instantaneous injection case, such that $\dot{n}_\text{inj}=0$ after the injection redshift $z_\text{inj}$. Thus radio photons are only absorbed after injection into the IGM and not replenished. The photons have a finite lifetime, which can be quantified via the optical depth:
\begin{equation}
    \tau_\text{ff}(\nu,z) = \int_{z_\text{inj}}^z \Gamma_\text{ff}(x_\text{e}, T_\text{K}, \nu')\dfrac{{\rm d}t}{{\rm d}z'}{\rm d}z',
    \label{EQN:tau_ff}
\end{equation}
where $\nu' = \nu(1+z')/(1+z)$ is the redshifted frequency of the photon at redshift $z'$. Thus we get the simplified evolution of the excess photon occupation number:
\begin{equation}
    \Delta n(\nu,z) = \Delta n_\text{inj}(\nu_\text{inj})\,e^{-\tau_\text{ff}(\nu,z)},
    \label{EQN:occupation_number_evolution_simplified}
\end{equation}
where $\nu_\text{inj} = \nu(1+z_\text{inj})/(1+z)$ is the corresponding physical frequency at the injection redshift.

Finally, the resultant heating rate per hydrogen atom in the IGM due to free-free absorption of these excess radio photons is given by an integral over the entire spectrum of the excess radio background:
\begin{equation}
   \epsilon_\text{SPH} = \dfrac{1}{n_\text{H}}\int_0^\infty \Gamma_\text{ff}(x_\text{e}, T_\text{K}, \nu)\,\frac{8\pi h \nu^3}{c^3}\, \Delta n(\nu, z)\, {\rm d}\nu,
    \label{EQN:eps_SPH}
\end{equation}
where $n_\text{H}$ is the large-scale proper hydrogen number density.

\subsubsection{Subtlety of the two-phase IGM}
\label{SUBSUBSEC:two_phase_IGM}

One caveat in the modelling of \citet{2023MNRAS.523.1908A} and \citet{2024MNRAS.534..738C} is the assumption of a one-phase IGM, with a uniform global free electron fraction $X_\text{e} \approx Q_\text{HII} + x_\text{e}$ at kinetic temperature $T_\text{K}$. In reality, the IGM is a two-phase medium consisting of fully ionized HII bubbles at $T_\text{HII} \sim \SI{10^4}{K}$ with a volume filling fraction $Q_\text{HII}$, and a neutral IGM at $T_\text{K}(z\approx 20) \sim \SI{10}{K}$ with $x_\text{e} \sim \SIrange{10^{-4}}{10^{-3}}{}$. By definition, only the neutral phase produces the 21-cm signal, and thus only the heating rate there is relevant. Since the free-free absorption rate is $\propto x_\text{e}^2 T_\text{K}^{-3/2}$, conflating the two phases overestimates the heating rate of the neutral IGM by a factor of $\sim (X_\text{e}/x_\text{e})^2$. This becomes particularly critical in the earliest stages of reionization, since $Q_\text{HII}$ moves from few $\times\,10^{-3}$ at $z\sim20$ to few $\times\,10^{-2}$ at $z\sim15$, while $x_\text{e}$ remains at a few $\times\,10^{-4}$. Thus, the SPH rate is overestimated by factors of $\sim 10^2$ and $\sim 10^4$, respectively. In practice the additional SPH raises $T_\text{K}$ and the $T_\text{K}^{-3/2}$ dependence partly self-regulates it, but the overestimation is still significant.

This two-phase nature of IGM is naturally accounted for in 3D semi-numerical simulations of the 21-cm signal. Thus, it forms part of our motivation for the implementation of this mechanism, which we shall describe in the next section.

\section{Simulation framework}
\label{SEC:simulation}

\subsection{\simcode{}}
\label{SUBSEC:21cmSPACE}

We use the semi-numerical simulation code \simcode{}\footnote{See also \href{https://www.cosmicdawnlab.com/21cmSPACE}{https://www.cosmicdawnlab.com/21cmSPACE}.} to model the evolution of the IGM and 21-cm signal during the Cosmic Dawn and EoR, from $z=50$ to $z=6$. For a detailed description of the code, we refer the reader to recent works \citep{2025MNRAS.542.2292D,2025MNRAS.541.3113L}, and provide a brief overview here of relevant physics and implementation.

The simulations begin with cosmological initial conditions over a comoving box of size $(\SI{384}{Mpc})^3$ with $128^3$ voxels. Initial large-scale overdensity fields $\delta$ and baryon-dark matter streaming velocity $v_\text{bc}$ \citep{2010PhRvD..82h3520T} are initialized using \textsc{Camb} \citep{2011ascl.soft02026L}, assuming \textit{Planck 2013} best-fit $\Lambda$CDM cosmology \citep{2014A&A...571A..16P}, and evolved linearly through time. The gas kinetic temperature $T_\text{K}$ and ionized fraction $x_\text{e}$ are initialized using \textsc{Recfast} \citep{2011ascl.soft06026S} and solved using Runge-Kutta at each time-step. Star-formation is modelled using the hybrid halo mass function of \citet{2011MNRAS.418..906T} as implemented in 
\citet{2012MNRAS.424.1335F}, for halos above virial circular velocity $V_c=\SI{4.2}{km/s}$ (the molecular cooling threshold). Star-formation is suppressed in low-mass halos through streaming velocities \citep{2012MNRAS.424.1335F,2022MNRAS.511.3657M}, inhomogeneous Lyman-Werner feedback \citep{2013MNRAS.432.2909F,2022MNRAS.511.3657M} and photoheating feedback \citep{2013MNRAS.432.3340S,2016MNRAS.459L..90C}. Above the star-formation threshold, all halos undergo a single burst of Pop~III star-formation with efficiency $f_\mathrm{\star,III}=0.5\%$ and a log-flat IMF in the mass range $\SIrange{2}{180}{M_\odot}$ \citep{2022MNRAS.516..841G,2025NatAs...9.1268G}, followed by a period of recovery due to supernovae feedback $t_\text{delay}=\SI{30}{Myr}$ \citep{2022MNRAS.514.4433M} that delays gas collapse into Pop~II stars. This is followed by continuous Pop~II star-formation with a log-flat suppression in the molecular cooling regime \citep{2001ApJ...548..509M,2013MNRAS.432.2909F} and a flat efficiency $f_\mathrm{\star,II}=1\%$ in the atomic cooling regime.

Lyman-$\alpha$ radiative transfer is modelled using the multiple-scattering and heating prescription of \citet{2021MNRAS.506.5479R} and the SED models of \citet{2005ApJ...626....1B} and \citet{2022MNRAS.516..841G} for Pop~II and Pop~III stars respectively (including Lyman-Werner bands). For X-ray heating, we assume the high-mass X-ray binary SED model of \citet{2013ApJ...776L..31F}, with a bolometric luminosity $L_\text{X}/\text{SFR} = f_\text{X} \times (\SI{3\times 10^{40}}{erg~s^{-1}~M_\odot^{-1}~yr})$, and vary $f_\text{X}$, taken to be the same for Pop~II and Pop~III stars, as a free parameter. Thus the heating rate of the IGM is given by \citep[e.g.][]{2006PhR...433..181F,2011MNRAS.411..955M}:
\begin{align}
    \label{EQN:TK_evolution}
    \frac{{\rm d}T_\text{K}}{{\rm d}z} &= \frac{2 T_\text{K}}{1 + z} + \frac{2 T_\text{K}}{3(1 + \delta)} \frac{d\delta}{dz} - \frac{T_\text{K}}{1 + x_\text{e}} \frac{{\rm d} x_\text{e}}{{\rm d}z} \\
    &\quad + \frac{2}{3 k_\text{B} (1 + f_{\text{He}} + x_\text{e})}\dfrac{{\rm d}t}{{\rm d}z} \left( \epsilon_X + \epsilon_{\text{Compton}} + \epsilon_{\text{Ly}\alpha} + \epsilon_\text{SPH} \right) \nonumber
\end{align}
where $\epsilon_X$ is the X-ray heating rate, $\epsilon_{\text{Compton}}$ is the Compton heating rate, $\epsilon_{\text{Ly}\alpha}$ is the Lyman-$\alpha$ heating rate, and $\epsilon_\text{SPH}$ is the soft-photon heating rate from Equation~\ref{EQN:eps_SPH}. We do not include the 21-cm-mediated heating from the radio background \citep[proposed by][]{2018PhRvD..98j3513V} in this work as it remains contested \citep{2021RNAAS...5..126M}. With the hyperfine levels in steady state, as the latter argues, the heating rate would be $\ll 1\%$ of soft-photon heating and thus negligible.

Ionization is modelled in a two-phase IGM, where HII bubbles are identified with the excursion-set criterion $\zeta_\text{ion} f_\mathrm{coll}(\mathbf{x},z,R) \geq 1 - x_\text{e}$ \citep{2004ApJ...613....1F,2014MNRAS.443..678P} on any scale $R$ up to a maximum mean free path of ionizing photons $R_\mathrm{mfp}=\SI{50}{Mpc}$ \citep[e.g.][]{2023ApJ...955..115Z}. Here, $f_\text{coll}(\mathbf{x},R)$ is the fraction of baryons collapsed into galaxies averaged over a volume of radius $R$ centered at $\mathbf{x}$, and we assume that  the ionizing efficiency $\zeta_\text{ion}$ is the same for both Pop~II and Pop~III galaxies, and vary it as a free parameter in this work. Cells that do not meet the above criterion are considered partially ionized by unresolved bubbles filling a volume fraction $Q_\text{HII} = \zeta_\text{ion} f_\mathrm{coll}(\mathbf{x},z)$. Ionization from long range agents like X-rays is then calculated in the neutral IGM using the following equation:
\begin{equation}
    \dfrac{{\rm d}x_\text{e}(z)}{{\rm d}z} = \dfrac{{\rm d}t}{{\rm d}z}\left[\Lambda_\text{ion,X} - C_\text{HII}\,\alpha_\text{B} n_\text{H}x_\text{e}^2
    \right],
    \label{EQN:xe_evolution}
\end{equation}
where $\Lambda_\text{ion,X}$ is the X-ray ionization rate per baryon, $C_\text{HII}=\langle n^2 \rangle / \langle n \rangle^2 \approx 1$ is the clumping factor, $\alpha_\text{B}$ is the case-B recombination coefficient. Thus, the overall neutral hydrogen fraction in the IGM is given by $x_\text{HI} = 1 - Q_\text{HII} - x_\text{e}$.

The 21-cm differential brightness temperature is then calculated for each voxel using \citep[e.g.][]{1997ApJ...475..429M,2006PhR...433..181F,2012RPPh...75h6901P}:
\begin{equation}
    T_{21}(\mathbf{x},z) = \left(1-e^{-\tau_{21}}\right)\dfrac{T_\text{S}(z)-T_\text{rad}(\nu_{21},z)}{1+z},
    \label{EQN:T21_equation}
\end{equation}
where $\tau_{21}$ is the 21-cm radiation optical depth, and $T_\text{S}$ is the spin temperature of neutral hydrogen gas defined by the relative population of the hyperfine levels: $n_1/n_0 = 3\,\text{e}^{-T_\star/T_\text{S}}$. The spin temperature is governed by the balance between collisional and radiative processes, and is given by \citep[e.g.][]{2006PhR...433..181F,2018PhRvD..98j3513V}:
\begin{equation}
     T_\text{S}^{-1} = \dfrac{x_\text{rad}T_\text{rad}^{-1} + x_\alpha T_\text{C}^{-1} + x_\text{c} T_\text{K}^{-1}}{x_\text{rad} + x_\alpha + x_\text{c}}.
    \label{EQN:TS_equation}
\end{equation}
where the terms $x_\text{rad}$, $x_\alpha$ and $x_\text{c}$ are the relative coupling strengths to the radiation background, the Ly$\alpha$ background via the Wouthuysen-Field coupling mechanism \citep{1952AJ.....57R..31W,1958PIRE...46..240F}, and collisional processes respectively \citep[e.g.][]{1956ApJ...124..542P,2005ApJ...622.1356Z}. In regions of the Universe where $T_\text{S}>T_\text{rad}$, the signal is seen in emission, and where $T_\text{S}<T_\text{rad}$, the signal is seen in absorption. 

Averaging over the cosmic volume gives us the global 21-cm signal $T_{21}(z) = \langle T_{21}(\mathbf{x},z)\rangle$, while the spatial fluctuations are quantified by the dimensionless power spectrum $\Delta_{21}^2(k,z) = (k^3/2\pi^2)P_{21}(k,z)$, where $P_{21}(k,z)$ is the 3D power spectrum of the brightness temperature field.

\subsection{Evolution of the radio background}
\label{SUBSEC:radio_background}

As the focus of this work is on the phenomenological excess radio background, we do not model radio emissions from astrophysical sources. We use the synchrotron-like SED in Equation~\ref{EQN:Arad_model}, defined by the amplitude $A_\text{rad}$, over the frequency range $\nu_\text{inj,min}$ to $\nu_\text{inj,max}=\SI{10}{GHz}$ in $n_\text{bins}=100$ logarithmically spaced frequency bins\footnote{We tested the code with $n_\text{bins}=400$ and found differences in $T_\text{K}$ below $0.1\%$.}. We vary both $A_\text{rad}$ and $\nu_\text{inj,min}$ as they together determine the number and frequencies of photons available for SPH. Note that $\nu_\text{inj,min}$ is not the frequency limit for the free-free absorption integral in Equation~\ref{EQN:eps_SPH}, but the cutoff at which the injected spectrum is truncated. After injection at redshift $z_\text{inj}=50$, the photons are redshifted and absorbed (without replenishment).

\subsubsection{Attenuation of the radio background}
\label{SUBSUBSEC:attenuation}

The radio background in principle differs from voxel to voxel, as radio photons traverse the IGM and are absorbed at different rates depending on the local properties of the gas. The photons that are easily absorbed, i.e. $\Gamma_\text{ff} > H(z)$, and thus contribute to heating have mean free paths of $l_\text{ff} = (1+z)c/\Gamma_\text{ff} \lesssim (1+z)c/H(z)\sim \SIrange{10^2}{10^3}{cMpc}$. This is much larger than our $\SI{3}{cMpc}$ resolution, so the spectrum in a given voxel is set by the absorption along a path through many voxels. Rather than tracking $128^3\times100$ frequency bins, which would require computationally expensive radiative transfer, we follow a single global radio background in the simulation box. The global free-free absorption rate $\bar{\Gamma}_\text{ff}$ is evaluated at the mean density $\bar{n}_\text{H}$ and the box-averaged $\langle x_\text{e}\rangle$ and $\langle T_\text{K}\rangle$. For each simulation step of $\Delta z = 1$, the incremental $\Delta\tau_\text{ff}$ is calculated by trapezoidal integration of $\bar{\Gamma}_\text{ff}$ evaluated at $n_\text{z}=10$ redshift steps\footnote{We tested the heating calculation step by increasing $n_z=100$ and find that it changes the SPH rate by $<0.01\%$.} between $z$ and $z + \Delta z$. This is then used to attenuate the global radio background, as in Equation~\ref{EQN:occupation_number_evolution_simplified}, over that step.

On the other hand, the heating rate, as defined in Equation~\ref{EQN:eps_SPH}, is calculated in each voxel from the local free-free absorption rate $\Gamma_\text{ff}(\mathbf{x})$, evaluated using the local values of $n_\text{H}(\mathbf{x})$, $x_\text{e}(\mathbf{x})$ and $T_\text{K}(\mathbf{x})$, and the redshift step-averaged global radio background. In such a scheme, the heat deposited therefore matches the energy removed from the background only when $\langle(1+\delta)^2x_\text{e}^2T_\text{K}^{-3/2}\rangle \approx \langle x_\text{e}\rangle^2\langle T_\text{K}\rangle^{-3/2}$. This holds while the IGM is cold and nearly uniform, but becomes increasingly erroneous once X-ray heating and ionization make $x_\text{e}$ and $T_\text{K}$ strongly inhomogeneous. To test this assumption, we compare the volume-averaged local absorption rate with the global one, and find that the heat deposited exceeds the energy lost by the background by $\lesssim 1\%$ at $z \gtrsim 20$ and $\lesssim 10\%$ at $z \gtrsim 14$. This means that the radio background attenuation is under-estimated, and subsequently the heating, over-estimated due to the simplistic scheme. The magnitude of this effect on $T_\text{K}$, and hence the 21-cm signal, is much smaller still, of order percent.\footnote{The dominant mismatch comes from absorption in ionized regions being under-estimated, by up to a factor of $\approx 1.5$ in our fiducial model (described later in Section~\ref{SEC:results}). If this energy was correctly subtracted from the radio background, the SPH would reduce by up to $\sim \SIrange{20}{30}{\%}$ at $z \lesssim 15$. However, since most of the heating occurs early, $T_\text{K}$ changes by $<2\%$ near the 21-cm global signal absorption trough.}

\subsubsection{Accounting for the two-phase IGM}
\label{SUBSUBSEC:accounting_for_two_phase_IGM}

As discussed in Section~\ref{SUBSUBSEC:two_phase_IGM}, one must account for the two-phase nature of the IGM to accurately model the heating due to soft photons. Distinguishing the neutral and ionized phases in a semi-numerical setup is trivial, as the heating of the neutral IGM is calculated using $x_\text{e}$ and $T_\text{K}$ in Equation~\ref{EQN:eps_SPH}. In addition to this however, we also need to account for the attenuation of the radio background by the ionized bubbles. Although individual bubbles remain optically thin, the cumulative effect of the bubble population can be significant. We include this effect in our modelling by calculating the effective free-free absorption rate $\bar{\Gamma}_\text{ff,eff}$ as a weighted sum of the neutral and ionized phases: 
\begin{align}
    \bar{\Gamma}_\text{ff,eff}(\nu, z) = \left(1 - \langle Q_\text{HII} \rangle\right)
        \bar{\Gamma}_\text{ff}&\left(\langle x_\text{e} \rangle, \langle T_\text{K} \rangle, \nu\right) \nonumber \\ 
        &+ \langle Q_\text{HII} \rangle\, C_\text{HII}\,
        \bar{\Gamma}_\text{ff}\left(1 + f_\text{He}, T_\text{HII}, \nu\right).
    \label{EQN:gamma_eff}
\end{align}
The effective free-free absorption rate determines the attenuation of the global radio background in the simulation box. The first term captures the absorption in the neutral IGM, which is relevant to the 21-cm signal (although the heating rate is calculated using the local values of $x_\text{e}$ and $T_\text{K}$ in each voxel, not the global values). The second term is the absorption in the ionized IGM, which can impart an indirect effect by depleting the reservoir of low-frequency photons. From Equation~\ref{EQN:gamma_ff}, the second term becomes dominant when $\langle Q_\text{HII} \rangle \gtrsim (x_\text{e}^2 T_\text{K}^{-3/2})/(C_\text{HII} (1 + f_\text{He})^2 T_\text{HII}^{-3/2})$ up to Gaunt factors. For $T_\text{K} \gtrsim \SI{10}{K}$ and $x_\text{e} \sim \text{few}\,\times\,\SI{10^{-{4}}}{}$ at $z\sim20$, this corresponds to $Q_\text{HII} \gtrsim 10^{-4}-10^{-3}$, which is easily satisfied at $z\lesssim 20$.

Note that in the calculations above, and throughout this work, we fix the clumping of ionized regions to $C_\text{HII}=1$ and their temperature to $T_\text{HII} = \SI{10^4}{K}$; if the clumping is increased to $C_\text{HII}=3$, the free-free absorption rate inside the HII bubbles would triple. Our choice is somewhat conservative to avoid overestimating the effect of HII absorption.

\begin{figure*}
    \centering
    \includegraphics[width=\textwidth]{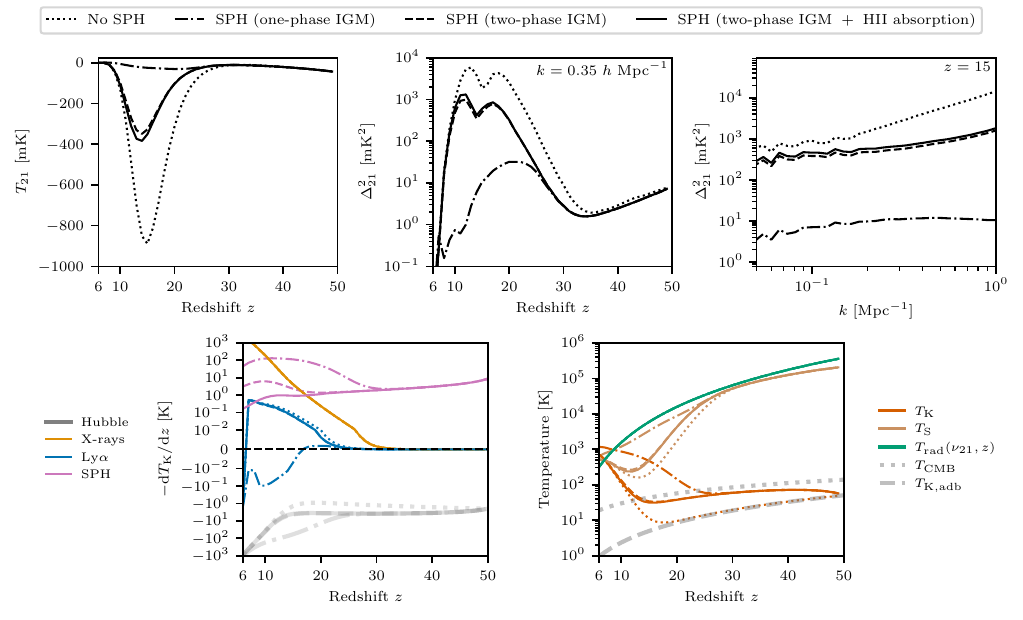}
    \caption{The effect of soft-photon heating under different modelling assumptions for the fiducial parameter set, corresponding to $A_\text{rad}=0.1$, $\nu_\text{inj,min}=\SI{1}{MHz}$, $\zeta_\text{ion}=10$, and $f_\text{X}=1$. The top panels show the global 21-cm signal and 21-cm power spectrum at fixed $k=0.35\,h\text{Mpc}^{-1}$ and $z=15$, while the bottom panels show the volume-averaged heating rates and relevant temperature evolution in the IGM. From the dotted and solid lines, it is clear that SPH has a significant impact on the signal (although model dependent as shown later in Figure~\ref{FIG:variations} and Figure~\ref{FIG:variations_IGM}) in the presence of a radio background injected during the Dark Ages. The strength of the effect also depends on the modelling assumptions regarding the IGM: it is the strongest in the case of the one-phase IGM approximation ($\approx 97\%$ suppression of the global absorption signal), and is considerably weaker in the most realistic scenario of the two-phase IGM with HII absorption ($\approx 50-60\%$ suppression). This is a direct result of the heating rates differing by about two orders of magnitude at Cosmic Dawn. The inclusion of radio background attenuation due to absorption in bubbles further reduces the heating rate in the neutral IGM (although modestly for this fiducial choice of parameters), and thus the effect of SPH on the 21-cm signal.}
    \label{FIG:fiducial}
\end{figure*}

\section{Results}
\label{SEC:results}

\begin{figure*}
    \centering
    \includegraphics[width=\textwidth]{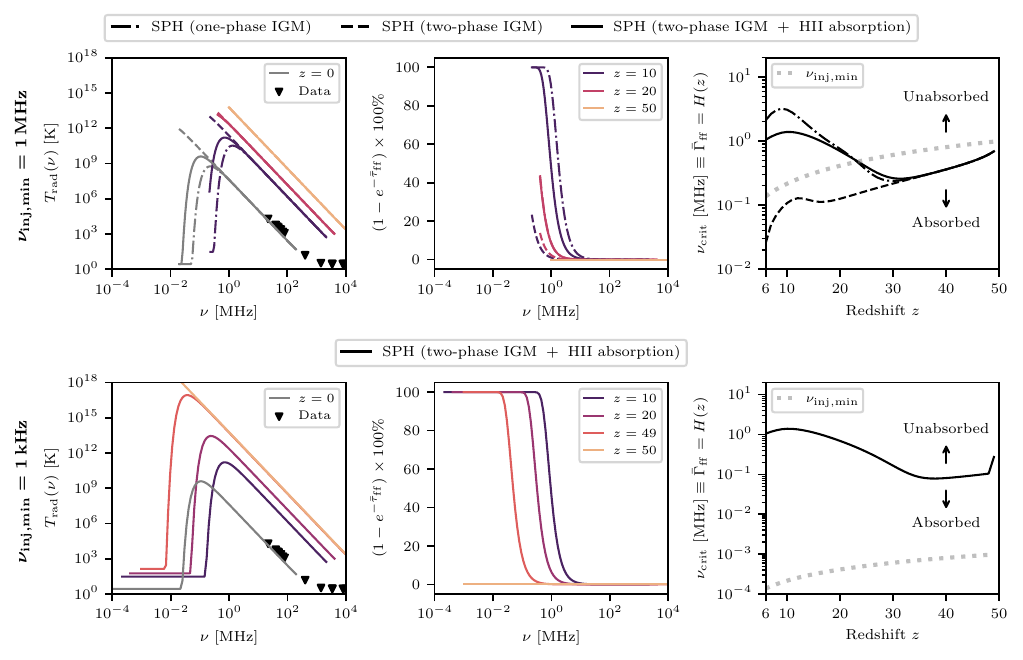}
    \caption{The first column on the left shows radio background temperature as a function of frequency at different redshifts after injection at $z_\text{inj}=50$. Below $z=6$, the radio background is free-streamed to $z=0$ where we also show the ARCADE\,2\,/\,LWA\,1 excess for comparison \citep[Table 2 of][]{2018ApJ...858L...9D}. The second column in the middle shows the percentage of radio background absorbed by the IGM (in total, by both neutral and ionized phases) as a function of redshift. The third column on the right shows the evolution of the critical frequency $\nu_\text{crit}$, defined as the frequency at which photons are absorbed efficiently (i.e. within a Hubble time). As $\Gamma_\text{ff} \propto \nu^{-2}$, this is naturally the lowest frequency photons. The top row shows this for the fiducial parameters, with $\nu_\text{inj,min}=\SI{1}{MHz}$, while the bottom row shows this for $\nu_\text{inj,min}=\SI{1}{kHz}$. The latter shows that any photons $\ll \nu_\text{crit}$ are absorbed within the first redshift step after injection, from $z=50$ to $z=49$, raising the IGM temperature instantaneously to $\gtrsim \SI{100}{K}$. Furthermore, absorption by HII bubbles becomes important when the radio background is depleted (i.e. percentage absorbed $\rightarrow 100\%$). }
    \label{FIG:radio}
\end{figure*}

\begin{table}
    \centering
    \renewcommand*{\arraystretch}{1.1}
    \caption{Parameters of the simulation suite. Each parameter is varied in turn, with the others kept at their fiducial values. The values of $A_\text{rad}$ correspond to $0.0005$, $0.005$, $0.05$, $0.5$, $5$, and $50$ times the ARCADE\,2\,/\,LWA\,1 excess. The values of $\zeta_\text{ion}$ correspond to
    $\tau_\text{CMB} \approx 0.051$, $0.061$, $0.067$, and $0.076$.}
    \label{TAB:suite}
    \begin{tabular}{lcc}
        \hline
        Parameter & Fiducial & Variations \\
        \hline
        $A_\text{rad}$ & $0.1$ & $10^{-4}$, $10^{-3}$, $10^{-2}$, $1$, $10$\\
        $\nu_\text{inj,min}$ [MHz] & $1$ & $10^{-3}$, $10^{-2}$, $10^{-1}$, $1$, $10$, $100$ \\
        $f_\text{X}$ & $1$ & $0.01$, $0.1$, $10$, $100$ \\
        $\zeta_\text{ion}$ & $10$ & $5$, $15$ \\
        \hline
    \end{tabular}
\end{table}

In order to explore a range of astrophysical scenarios, we pick a fiducial model with $A_\text{rad}=0.1$ ($\sim 50\%$ of the ARCADE\,2\,/\,LWA\,1 excess), $\nu_\text{inj,min} = \SI{1}{MHz}$ (which we discuss later in more detail), $f_\text{X}=1$ \citep[e.g.][]{2013ApJ...776L..31F,2025MNRAS.542.2292D}, and $\zeta_\text{ion}=10$ (corresponding to $\tau_\text{CMB} \approx 0.067$). We then vary each of these parameters in turn, keeping the others at their fiducial values as tabulated in Table~\ref{TAB:suite}. 

The amplitude of the excess radio background $A_\text{rad}$ is varied over a wide range, from $10^{-4}$ to $10$, spanning \mbox{$5\times10^{-4}$} to $50$ times the ARCADE\,2\,/\,LWA\,1 excess. Since the free-free absorption rate $\Gamma_\text{ff} \propto \nu^{-2}$, the results are most sensitive to the low-frequency cutoff $\nu_\text{inj,min}$, which we vary from $\SI{1}{kHz}$ to $\SI{100}{MHz}$. Lastly, we vary the X-ray efficiency $f_\text{X}$ from $0.01$ to $100$, and the ionizing efficiency $\zeta_\text{ion}$ from $5$ to $15$, corresponding to $\tau_\text{CMB} \approx 0.051$ to $0.076$.

Furthermore, to isolate the effect of different IGM assumptions, we differentiate between four models: (i) no SPH; (ii) SPH with a one-phase IGM where we use a global $\langle X_\text{e} \rangle = \langle Q_\text{HII} \rangle + \langle x_\text{e} \rangle$ but local $T_\text{K}(\mathbf{x})$ in Equations~\ref{EQN:gamma_ff} and \ref{EQN:eps_SPH}, and a corresponding single attenuation term in Equation~\ref{EQN:gamma_eff}. Thus, the electrons in HII bubbles are effectively spread uniformly across the box and heat all of the IGM, mimicking the global modelling of 
\citet{2024MNRAS.534..738C}. This $X_\text{e}$ is not used for any other heating rates, and does not affect the rest of the simulation model; (iii) SPH with a two-phase IGM, where we differentiate between neutral and ionized phases, by using $x_\text{e}(\mathbf{x})$ and $T_\text{K}(\mathbf{x})$ in Equations~\ref{EQN:gamma_ff} and \ref{EQN:eps_SPH}, but do not include the absorption of the radio background by HII bubbles in Equation~\ref{EQN:gamma_eff} (i.e., dropping the second term); and finally (iv) SPH with a two-phase IGM and including the absorption of the radio background by HII bubbles. Model (i) serves as the reference without SPH and model (iv) as our most complete, realistic treatment of SPH; models (ii) and (iii) on the other hand isolate the effect of neglecting the two-phase nature of the IGM and the effect of HII bubble absorption, respectively.

\subsection{Impact of SPH on the fiducial model}
\label{SUBSEC:results_fiducial_model}

The results for the fiducial parameters are shown in Figure~\ref{FIG:fiducial}. Most generally, we find that SPH is an important effect, with 21-cm signal suppression of order tens of percents during Cosmic Dawn, that needs to be accounted for in the presence of an excess radio background from the Dark Ages. We shall first explore the effect of SPH on the 21-cm signal for the four IGM models described in the previous section, assuming the fiducial parameters.

\subsubsection{Strength of SPH in two-phase IGM}
\label{SUBSUBSEC:one_vs_two_phase}

We find that the effect of SPH is significantly altered between the one-phase and two-phase models. The top left panel shows the evolution of the global 21-cm signal, where the no-SPH case reaches $T_{21} = \SI{-889}{mK}$ at $z\sim 15$. The one-phase model almost completely wipes out the absorption trough to $T_{21} = \SI{-31}{mK}$ (a suppression of $\sim 97\%$  compared to neglecting SPH)\footnote{This conclusion is qualitatively in line with the results of \citet{2024MNRAS.534..738C} who find that synchrotron-like backgrounds can suppress a $T_{21}\approx \SI{-900}{mK}$ absorption trough to $|T_{21}| \ll \SI{100}{mK}$, essentially erasing it, although a one-to-one comparison is harder due to differences in astrophysical modelling. For reference, the `optimistic' noise thresholds for global signal experiments, such as REACH, are generally $\approx \SI{25}{mK}$. Thus, signals derived from the one-phase IGM assumption would be near-undetectable.}, while the two-phase model with HII absorption only reduces it to $T_{21} \approx \SI{-384}{mK}$ (a suppression of $\sim 57\%$). 

This is still a strong suppression, and can be understood better in terms of the evolution of the global kinetic temperature $T_\text{K}$ and the heating rates, shown in the bottom panels of Figure~\ref{FIG:fiducial}. The SPH rate increases from $\SI{2}{K}$ per unit redshift at $z\approx 30$ to $\SI{50}{K}$ at $z \approx 20$ and finally above $\SI{100}{K}$ per unit redshift at $z \lesssim 15$ for the one-phase model. It dominates the heating in this model down to $z\sim 10$, after which X-ray heating takes over. On the other hand, the two-phase model shows a more modest SPH rate of $\lesssim \SI{3}{K}$ per unit redshift throughout the redshift range (increasing to $\sim \SI{5}{K}$ per unit redshift if you do not include HII absorption), which is a factor of $40$ lower than the one-phase model at $z \approx 20$, and a factor of $120$ times lower at $z \approx 15$. This matches the order of magnitude estimates from Section~\ref{SUBSUBSEC:two_phase_IGM}. In the two-phase IGM models, SPH dominates over X-ray heating at $z \gtrsim 20$, and offsets over $25\%$ of Hubble cooling. Most of the suppression of the 21-cm signal in the two-phase model comes from early heating of the IGM at $z \gtrsim 20$, raising its temperature to $T_\text{K}(z=20) \approx \SI{40}{K}$ above the adiabatic cooling floor of $T_\text{K,adb}(z=20) \approx \SI{10}{K}$. Meanwhile, the one-phase model continues significantly heating the IGM past the Cosmic Dawn trough into the EoR, with $T_\text{K}(z=20) \approx \SI{150}{K}$.

Beyond the global evolution, we expect the contribution of our SPH model to temperature fluctuations (i.e. $\delta T_\text{K}/T_\text{K}$) to be smoother than X-rays, since the driving radio background is homogeneous. Nonetheless, since the SPH rate is calculated in each voxel depending on its overdensity, $x_\text{e}$ and $T_\text{K}$, there can be second-order fluctuations derived from those inhomogeneities. Figure~\ref{FIG:fiducial} shows the 21-cm power spectrum in the top center and right panels. At fixed $k$ for the no-SPH baseline model, the high redshift peak at $z\sim 20$ is dominated by fluctuations in the Ly$\alpha$ background, while the second peak at $z\sim 10$ is driven by fluctuations in the X-ray field. A third peak, coming from HII bubbles during the EoR, is seen when the 21-cm signal enters emission (or merges with the X-ray peak if $T_\text{rad} > T_\text{K}$ throughout reionization). The inclusion of SPH suppresses the peaks substantially. In the two-phase IGM with HII absorption, the Ly$\alpha$ peak drops from $\Delta_{21}^2(z=18)=\SI{4291}{mK^2}$ to $\Delta_{21}^2(z=17)=\SI{854}{mK^2}$ (a suppression of $80\%$), and the X-ray peak from $\Delta_{21}^2(z=13)=\SI{5863}{mK^2}$ to $\Delta_{21}^2(z=12)=\SI{1317}{mK^2}$ ($78\%$ suppression). The suppression and shift of $\Delta z \approx 1$ to lower redshift likely come from a combination of the reduced mean signal from extra heating (for the Ly$\alpha$ peak) and smoother gas temperature fields (for the X-ray peak). The suppression is more extreme for the one-phase IGM assumption; the Ly$\alpha$ peak is reduced by more than two orders of magnitude, to $\Delta_{21}^2(z\approx20)=\SI{32}{mK^2}$, and the X-ray peak is washed out entirely, leaving only a residual bump of $\Delta_{21}^2(z \approx 10)\lesssim\SI{1}{mK^2}$. The latter results from X-ray heating becoming dominant only at $z \lesssim 10$ (as shown in the bottom left panel of Figure~\ref{FIG:fiducial}), too late to imprint significant temperature fluctuations on account of a diminishing 21-cm signal.

\begin{figure*}
    \centering
    \includegraphics[width=\textwidth]{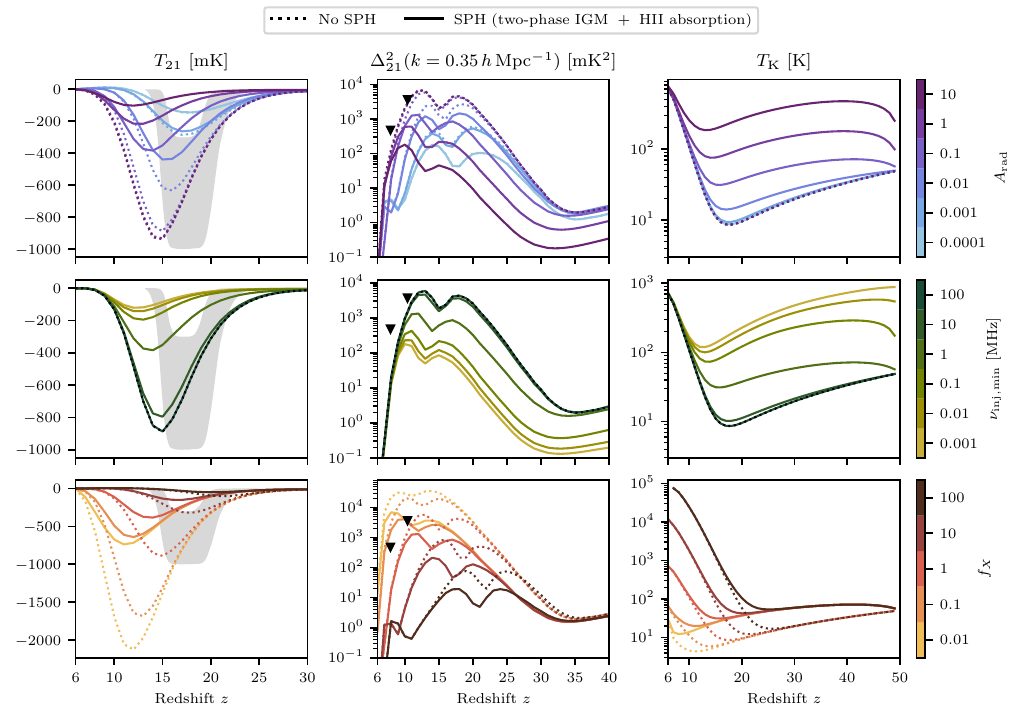}
    \caption{The effect of soft-photon heating for variations of the fiducial parameter set ($A_\text{rad}=0.1$, $\nu_\text{inj,min}=\SI{1}{MHz}$, $\zeta_\text{ion}=10$, and $f_\text{X}=1$). Each row varies one parameter at a time, keeping the others fixed at their fiducial values (Table~\ref{TAB:suite}). The variations with respect to $\zeta_\text{ion}$ are most interesting under different IGM modelling assumptions, and are shown in Figure~\ref{FIG:variations_IGM} instead. The first column shows the global 21-cm signal, with the grey band spanning the EDGES absorption profile \citep{2018Natur.555...67B}. The second column shows the power spectrum at fixed $k=0.35\,h\text{Mpc}^{-1}$, with black triangles showing the deepest \citet{2023ApJ...945..124H} constraints. Finally, the third column shows the evolution of the kinetic temperature $T_\text{K}$. The effect of SPH becomes more pronounced with increasing $A_\text{rad}$, with the values shown here spanning \mbox{$5\times10^{-4}$} to $50$ times the ARCADE\,2\,/\,LWA\,1 excess (the highest two values should be seen as extreme cases for theoretical exploration). The effect is also more pronounced with decreasing $\nu_\text{inj,min}$, which is arguably more critical since it is not physically capped like $A_\text{rad}$. The highest value of $\nu_\text{inj,min}=\SI{100}{MHz}$ is indistinguishable from the no SPH case, while the effect of SPH nearly converges by $\nu_\text{inj,min} \approx \SI{1}{kHz}$ since lower frequency photons hold increasingly less energy. Finally, SPH is important across all values of $f_\text{X}$. Weak X-rays naturally allow for SPH to dominate for longer, while strong X-rays shift the trough to earlier times, when the heat accumulated from SPH is still comparable, and source extra ionizations that enhance SPH. For clarity, we show the global signal troughs and power spectra peaks in Figure~\ref{FIG:21cm_troughs_and_peaks}.}
    \label{FIG:variations}
\end{figure*}

\begin{figure*}
    \centering
    \includegraphics[width=\textwidth]{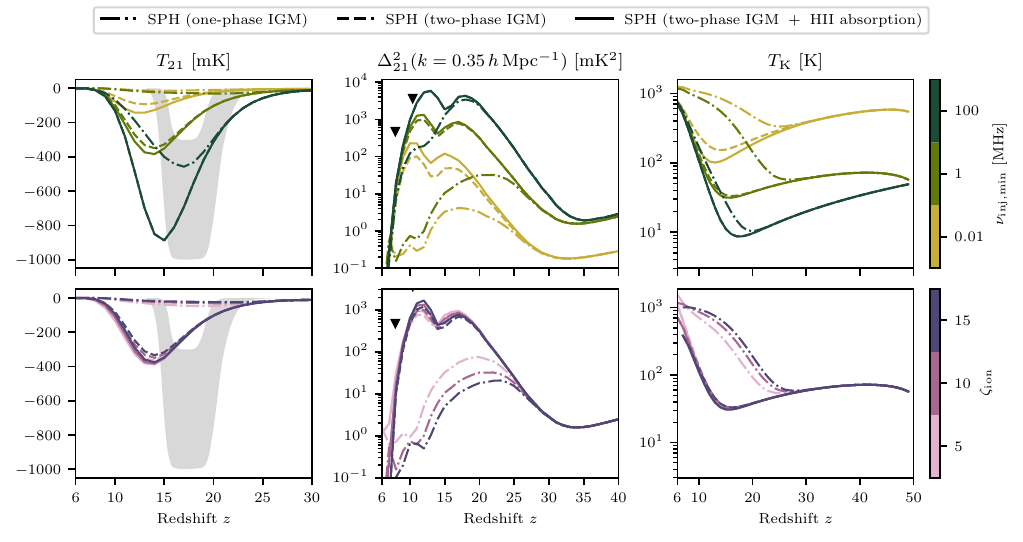}
    \caption{Analogous figure to Figure~\ref{FIG:variations}, but for different IGM modelling assumption and for varying parameters: $\nu_\text{inj,min}$ (top row), and $\zeta_\text{ion}$ (bottom row), keeping the others fixed at their fiducial values (Table~\ref{TAB:suite}). Note that the dark-green dashed line in the top row sits on top of the solid line and is thus not visible. The one-phase IGM assumption essentially erases the 21-cm signal for $\nu_\text{inj,min} \lesssim \SI{1}{MHz}$, while the two-phase IGM retains a significant portion of it. Accounting for absorption in the ionized IGM matters more for lower $\nu_\mathrm{inj,min}$ and higher $\zeta_\mathrm{ion}$, as HII bubbles absorb a larger share of the radio photons, leaving less to heat the neutral gas.}
    \label{FIG:variations_IGM}
\end{figure*}

\subsubsection{Bubble absorption in two-phase IGM}
\label{SUBSUBSEC:bubble_absorption}

Accounting for absorption within HII bubbles in the two-phase model has a modest effect on the 21-cm signal for the fiducial parameters, alleviating some of the heating of the neutral IGM and increasing the absorption trough from $T_{21} = \SI{-349}{mK}$ to $T_{21} = \SI{-384}{mK}$ (a difference of $\sim 10\%$). This is somewhat expected from our discussion at the end of Section~\ref{SUBSUBSEC:accounting_for_two_phase_IGM}. Although HII bubbles dominate the free-free absorption rate, the radio background may not be depleted enough to significantly alter the SPH rate in the neutral IGM. To illustrate this phenomenon clearly, we show the evolution of the global radio background in Figure~\ref{FIG:radio}. As $\Gamma_\text{ff} \propto \nu^{-2}$, the low-frequency photons at $\nu \ll \SI{10}{MHz}$ are most efficiently absorbed (much below observationally relevant frequencies). Comparing the attenuated radio background in the one-phase model and two-phase model without HII absorption, we find that both begin with $\approx 2.5\%$ of the injected photons absorbed (integrated over the whole frequency range) at $z \approx 30$, but the absorbed fraction increases quickly in the one-phase model to $10\%$ at $z\approx 20$, $40\%$ at $z\approx 15$ and $70\%$ at $z\approx 10$, while the two-phase model without HII absorption remains at $\lesssim 5\%$ attenuation throughout. With the inclusion of HII absorption, the attenuation tracks with the one-phase model but sits at $\approx 5-10\%$ lower, reaching $\sim 60\%$ at $z\approx 10$. Thus, HII bubbles do dominate in absorption, but only the lowest frequencies are completely depleted by $z\sim 10$, which is where the differences in the 21-cm signal come from. 

This can also be understood in terms of $\nu_\text{crit}$ defined such that $\Gamma_\text{ff} = H(z)$. Photons with $\nu < \nu_\text{crit}$ are promptly absorbed, while those near the $\nu_\text{crit}$ are absorbed more slowly and those with $\nu > \nu_\text{crit}$ are essentially unaffected. The lowest frequency bin of the injected radio background $\nu_\text{min}=\nu_\text{inj,min} \times (1+z)/(1+z_\text{inj})$, with $\nu_\text{inj,min}=\SI{1}{MHz}$ and $z_\text{inj}=50$, sits near the absorption threshold $\nu_\text{crit}$ and goes below it at $z \lesssim 25$ for the one-phase model and two-phase model with HII absorption, while it is never below it for the two-phase model without HII absorption. This shows that: (i) the lowest frequency photons are promptly absorbed for the former two models, thus giving comparable depletion times. In the case of the two-phase model with HII absorption, however, most of the energy is going into the already ionized HII bubbles, and not the neutral IGM; (ii) the effect of SPH will be most pronounced when $\nu_\text{inj,min} \lesssim \nu_\text{crit}$, which is the regime we explore in the next section.

\subsection{Effect of varying parameters on SPH}
\label{SUBSEC:results_variations}

In this section, we discuss the effect of varying the fiducial parameters, summarized in Table~\ref{TAB:suite}, on the 21-cm signal and the strength of SPH.

\subsubsection{Varying the radio amplitude $A_\text{rad}$}
\label{SUBSUBSEC:varying_Arad}

We vary the amplitude of the excess radio background $A_\text{rad}$, set to $0.1$ in the fiducial case, in the range $10^{-4}$ to $10$ which corresponds to \mbox{$5\times10^{-4}$} to $50$ times the ARCADE\,2\,/\,LWA\,1 excess. The first row of Figure~\ref{FIG:variations} shows the evolution of the global 21-cm signal, power spectrum and matter temperature $T_\text{K}$ for the no-SPH case and the two-phase SPH model with HII absorption. 

For $A_\text{rad} = 10^{-4}$, the 21-cm signal is close to that of standard astrophysical scenarios without an excess radio background, and SPH changes it by $\sim\SIrange{1}{2}{\%}$ only. With increasing $A_\text{rad}$, the 21-cm signal also increases (in the absence of SPH), before saturating at $T_{21} \approx -\SI{930}{mK}$ for $A_\text{rad} \gtrsim 0.1$. For such large $A_\text{rad}$, the coupling coefficients $x_\text{tot} \equiv x_\text{c} + x_\alpha \propto 1/T_\text{rad}$ become small and the spin temperature is only weakly coupled to the gas. With $x_\text{tot} \ll 1$, the spin temperature is $T_\text{S}^{-1} \approx T_\text{rad}^{-1} + x_\text{tot}T_\text{K}^{-1}$, and since $T_\text{rad} \gg T_\text{K}$, the 21-cm differential brightness temperature becomes $T_{21} \propto 1 - T_\text{rad}/T_\text{S} \approx -x_\text{tot}T_\text{rad}/T_\text{K}$, where $x_\text{tot}T_\text{rad}$ is independent of $T_\text{rad}$ and thus the signal depth is set by the coupling rates and the gas temperature alone\footnote{In any case, these models with large $A_\text{rad}$ should be considered as extreme scenarios since they require a radio background that far exceeds the ARCADE\,2\,/\,LWA\,1 observations.}. 

With the inclusion of SPH, the absorption trough decreases from $T_{21} = \SI{-285}{mK}$ to $T_{21} = \SI{-263}{mK}$ ($8\%$ suppression) for $A_\text{rad} = 10^{-3}$, from $T_{21} = \SI{-889}{mK}$ to $T_{21} = \SI{-384}{mK}$ ($57\%$ suppression) for the fiducial $A_\text{rad} = 0.1$, and from $T_{21} = \SI{-937}{mK}$ to $T_{21} = \SI{-103}{mK}$ ($89\%$ suppression) for $A_\text{rad} = 10$. Although this suppression grows monotonically, the trough depth with SPH does not. A stronger radio background deepens the signal until saturation at $A_\text{rad} \gtrsim 0.1$, whereas SPH keeps strengthening with $A_\text{rad}$. The absorption trough is thus deepest at $A_\text{rad}\sim 0.01$ where the signal is suppressed from $T_{21} = \SI{-634}{mK}$ to $T_{21} = \SI{-439}{mK}$ ($31\%$ suppression), beyond which stronger gas heating gives increasingly shallower signals. For ease of comparison, the trough depths as a function of $A_\text{rad}$ are shown in the top row of Figure~\ref{FIG:21cm_troughs_and_peaks} (and summarized in Table~\ref{TAB:troughs}). We shall discuss the implications of this in the context of EDGES-like signal models in Section~\ref{SUBSEC:EDGES}. 

In addition to the global signal amplitude, SPH also suppresses the peaks of the 21-cm power spectrum (bottom row of Figure~\ref{FIG:21cm_troughs_and_peaks}) in a similar manner to the fiducial model. The amplitude of the Ly$\alpha$ and X-ray peak are non-monotonic in $A_\text{rad}$, akin to the global signals; i.e., without SPH, they grow and saturate at $\Delta_{21}^2\approx\SI{4600}{mK^2}$ for the Ly$\alpha$ peak and $\Delta_{21}^2\approx\SI{6900}{mK^2}$ for the X-ray peak. However, with SPH, the peaks reach a maximum amplitude at $A_\text{rad} \sim \SIrange{0.01}{0.1}{}$, and decline thereafter to $\Delta_{21}^2=\SI{46}{mK^2}$ and $\Delta_{21}^2=\SI{181}{mK^2}$, respectively, at $A_\text{rad} = 10$. Both peaks are suppressed similarly for low $A_\text{rad}$, but the X-ray peak appears less suppressed than the Ly$\alpha$ peak with increasing $A_\text{rad}$. This is because SPH delays the X-ray peak into the EoR, where fluctuations from HII bubbles make up an increasing share of its power.

Note that in all cases explored here, even with the largest $A_\text{rad}$ models, the late-time injection ensures that $T_\text{K} \lesssim \SI{10^3}{K}$ soon after the injection. For early-time injections, as those considered in \citet{2024MNRAS.534..738C}, the IGM can be heated to $T_\text{K} \gtrsim \SI{10^4}{K}$ (see their $\Delta \rho/\rho = 10^{-5}$ case). In this regime, collisional ionization becomes important \citep[e.g.][]{2015MNRAS.451.2244C} and needs to be accounted for in the evolution equations for $x_{\rm e}$ (Eq.~\ref{EQN:xe_evolution}).

\subsubsection{Varying the radio cutoff $\nu_\text{inj,min}$}
\label{SUBSUBSEC:varying_nu_min}

\begin{figure*}
    \centering
    \includegraphics[width=\textwidth]{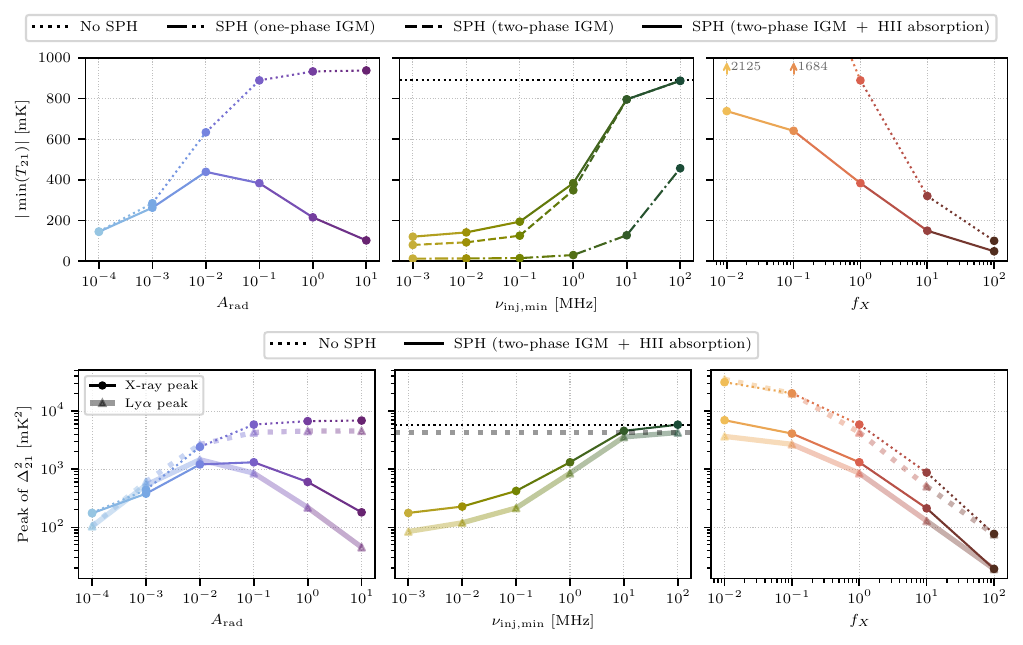}
    \caption{\textbf{Top row:} The maximum depth of the global 21-cm absorption signal during Cosmic Dawn, for the curves shown in Figure~\ref{FIG:variations}, as a function of $A_\text{rad}$ (left), $\nu_\text{inj,min}$ (center), and $f_\text{X}$ (right) with and without SPH. The center panel also includes the curves for different IGM modelling assumptions, as they play an increasingly important role for lower values of $\nu_\text{inj,min}$ (top row of Figure~\ref{FIG:variations_IGM}). \textbf{Bottom row}: The amplitude of the Ly$\alpha$ peak (triangle markers) and X-ray peak (circle markers) in the 21-cm power spectrum at $k = 0.35\,h\,\mathrm{Mpc^{-1}}$ for the same models. The two-phase IGM without HII absorption and one-phase IGM are omitted from the center panel to reduce the number of overlapping lines in the plot. Note that the `X-ray peak' can also include power from HII bubbles, increasingly so when SPH delays it into the EoR or for weak X-ray heating (so the label is only approximate).}
    \label{FIG:21cm_troughs_and_peaks}
\end{figure*}

The most important parameter for SPH, perhaps even more so than the amplitude of the excess radio background, is the low-frequency cutoff $\nu_\text{inj,min}$, which we vary from $\SI{1}{kHz}$ to $\SI{100}{MHz}$. 
The fiducial $\nu_\text{inj,min} = \SI{1}{MHz}$ is chosen to be close to the critical frequency $\nu_\text{crit}$, below which absorption is efficient at $z_\text{inj}=50$. This would mean that photons at some high redshift $z\gtrsim 50$ with frequencies $\nu_\text{inj,min} \lesssim \SI{1}{MHz}$ would have been promptly absorbed by $z=50$. In the same vein however, these photons would have contributed to early heating of the IGM before $z=50$, so the choice is somewhat arbitrary.

The second row of Figure~\ref{FIG:variations} shows the global 21-cm signal, power spectrum and matter temperature $T_\text{K}$ as a function of $\nu_\text{inj,min}$ for SPH with HII absorption. Here, the baseline signal is the no-SPH case of $T_{21} \approx \SI{-889}{mK}$ which does not vary with the cutoff. The highest frequency cutoff $\nu_\text{inj,min}=\SI{100}{MHz}$ is very similar to the no-SPH case ($<0.5\%$ suppression). This increases to $11\%$ at $\nu_\text{inj,min}=\SI{10}{MHz}$, and $57\%$ at the fiducial $\nu_\text{inj,min}=\SI{1}{MHz}$. The results become particularly interesting as we push the cutoff to lower values. Going further into the regime where photons are promptly absorbed at injection, i.e. $\nu < \nu_\text{crit} \approx \SI{0.5}{MHz}$ at $z_\text{inj}=50$ (as shown in Figure~\ref{FIG:radio}), the heating of the IGM starts to saturate and the suppression of the 21-cm signal converges: from $\nu_\text{inj,min}=\SI{100}{kHz}$ to $\SI{10}{kHz}$ and finally $\SI{1}{kHz}$, the suppression grows only from $78\%$ to $84\%$ and $86\%$. This convergence can be traced to two physical factors: (i) immediate absorption of photons below $\nu_\text{crit}$ within the first redshift step abruptly raises the matter temperature $T_\text{K}$ to $\gtrsim \SI{100}{K}$ and truncates the low-frequency end of the radio background, leaving fewer photons for heating at subsequent redshifts (as shown in the second row of Figure~\ref{FIG:radio}); (ii) the energy density per logarithmic frequency interval $= (8\pi k_\text{B}\nu^2/c^3)  \times T_\text{rad}(
\nu)\times \nu$ scales as $ \propto \nu^{0.4}$, which means that each decade lower in $\nu_\text{min}$ adds progressively less energy by a factor of $10^{0.4} \approx 2.5$ times to the heating of the IGM.

\begin{table*}
\centering
\caption{Depth of the global 21-cm absorption trough at $z\sim\SIrange{10}{20}{}$, with varying the amplitude of the excess radio background $A_\text{rad}$ on the left and varying the low-frequency cutoff $\nu_\text{inj,min}$ on the right. The percentage suppression of the absorption trough relative to the no-SPH case is shown in parentheses. The abbreviations 2P\,+\,HII, 2P and 1P refer to the two-phase IGM model with HII absorption, two-phase IGM model without HII absorption, and one-phase IGM model respectively. The top left and center panels of Figure~\ref{FIG:21cm_troughs_and_peaks} show a graphical representation of this table.}
\label{TAB:troughs}
\begin{tabular}{lcc@{\qquad\qquad}lccc}
\hline
\multicolumn{3}{c}{Varying $A_\text{rad}$ ($\nu_\text{inj,min} = \SI{1}{MHz}$)} &
\multicolumn{4}{c}{Varying $\nu_\text{inj,min}$ ($A_\text{rad} = 0.1$; no SPH: \SI{-889}{mK})} \\
\hline
$A_\text{rad}$ & No SPH & 2P\,+\,HII & $\nu_\text{inj,min}$ & 2P\,+\,HII & 2P & 1P \\
\hline
$10^{-4}$ & \SI{-146}{mK} & \SI{-145}{mK} (1\%)  & \SI{100}{MHz} & \SI{-887}{mK} (0\%)  & \SI{-887}{mK} (0\%)  & \SI{-457}{mK} (49\%) \\
$10^{-3}$ & \SI{-285}{mK} & \SI{-263}{mK} (8\%)  & \SI{10}{MHz}  & \SI{-795}{mK} (11\%) & \SI{-795}{mK} (11\%) & \SI{-128}{mK} (86\%) \\
$10^{-2}$ & \SI{-634}{mK} & \SI{-439}{mK} (31\%) & \SI{1}{MHz}   & \SI{-384}{mK} (57\%) & \SI{-349}{mK} (61\%) & \SI{-31}{mK} (97\%) \\
$0.1$     & \SI{-889}{mK} & \SI{-384}{mK} (57\%) & \SI{100}{kHz} & \SI{-195}{mK} (78\%) & \SI{-126}{mK} (86\%) & \SI{-16}{mK} (98\%) \\
$1$       & \SI{-933}{mK} & \SI{-216}{mK} (77\%) & \SI{10}{kHz}  & \SI{-142}{mK} (84\%) & \SI{-93}{mK} (90\%)  & \SI{-14}{mK} (98\%) \\
$10$      & \SI{-937}{mK} & \SI{-103}{mK} (89\%) & \SI{1}{kHz}   & \SI{-121}{mK} (86\%) & \SI{-80}{mK} (91\%)  & \SI{-13}{mK} (99\%) \\
\hline
\end{tabular}
\end{table*} 

In addition to the increased heating, the IGM treatment also matters more at lower $\nu_\text{inj,min}$, as shown in Figure~\ref{FIG:variations_IGM}. The one-phase model suppresses the signal even at the highest cutoff of $\nu_\text{inj,min}=\SI{100}{MHz}$, where the depth is halved, whilst the two-phase IGM models remain at $<0.5\%$ of the no-SPH case. The suppression rises to $86\%$ at $\nu_\text{inj,min}=\SI{10}{MHz}$ in the one-phase model (compared to $11\%$ for the two-phase models), and for $\nu_\text{inj,min} \lesssim \SI{1}{MHz}$ the signal is essentially wiped out, with suppression of $\SIrange{97}{99}{\%}$ and corresponding global signal amplitudes of $\ll \SI{50}{mK}$. The importance of HII absorption is also more pronounced for lower $\nu_\text{inj,min}$. It makes no difference for $\nu_\text{inj,min} \geq \SI{10}{MHz}$ and deepens the trough by only $10\%$ compared to the case without HII absorption at the fiducial $\SI{1}{MHz}$ (from $T_{21}=\SI{-349}{mK}$ to $T_{21}=\SI{-384}{mK}$), but rises to $\approx 50\%$ for $\nu_\text{inj,min} \leq \SI{100}{kHz}$ (e.g. from $T_{21}=\SI{-80}{mK}$ to $T_{21}=\SI{-121}{mK}$ at $\SI{1}{kHz}$). This is a result of the HII bubbles absorbing a fraction of the photons that would have otherwise heated the neutral IGM. For ease of comparison, the trough depths as a function of $\nu_\text{inj,min}$ are shown in the top row of Figure~\ref{FIG:21cm_troughs_and_peaks} (and summarized in Table~\ref{TAB:troughs}).

The power spectrum peaks follow the same trend (bottom row of Figure~\ref{FIG:21cm_troughs_and_peaks}). They are unaffected for the highest cutoff, and become increasingly suppressed for lower $\nu_\text{inj,min}$ before the suppression saturates. The peaks of the power spectrum are also shifted to lower redshifts, as it takes longer for X-rays to drive $T_\text{K}$ fluctuations in the gas already heated by SPH. The one-phase IGM assumption (shown in Figure~\ref{FIG:variations_IGM}) shows the same strong suppression of the Ly$\alpha$ peak and erasure of the X-ray peak as explained for the fiducial model.
      
With all this in mind, we conclude that the low-frequency cutoff $\nu_\text{inj,min}$ is the most important parameter for SPH. If the cutoff is $\ll \nu_\text{crit}$, the IGM is heated far above the adiabatic floor almost immediately after injection. The resulting 21-cm signal therefore depends on the assumptions about the injection itself: when it takes place, whether such an instantaneous injection is physically plausible, what sets the low-frequency cutoff. Nonetheless, whilst the one-phase IGM assumption essentially wipes out the 21-cm global signal at $\nu_\text{inj,min} \lesssim \SI{1}{MHz}$, the two-phase IGM model with HII absorption seems to converge to an amplitude of $|T_{21}| \gtrsim \SI{100}{mK}$.

\subsubsection{Varying astrophysical parameters $f_\text{X}$ and $\zeta_\text{ion}$}
\label{SUBSUBSEC:varying_astrophysics}

\begin{figure}
    \centering
    \includegraphics[width=\linewidth]{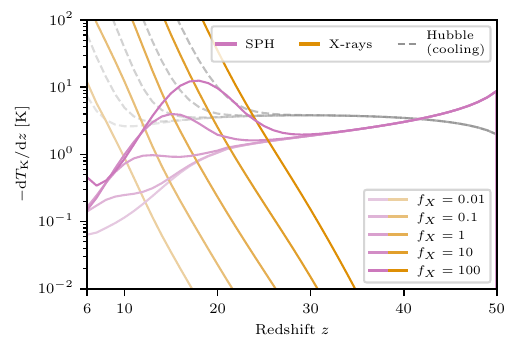}
    \caption{Heating rates from soft-photons (SPH) and X-rays for varying X-ray efficiency $f_\text{X}$, keeping the other parameters fixed at their fiducial values (Table~\ref{TAB:suite}). The grey dashed lines show Hubble cooling. Lower values of $f_\text{X}$ let SPH dominate the heating budget for longer, suppressing the 21-cm signal as one would expect. Higher values of $f_\text{X}$ retain a significant suppression for a different reason: the absorption trough is shifted to higher redshifts, where the cumulative heating from SPH is still comparable to that from the rapidly rising X-rays. SPH is further enhanced by X-ray-induced ionizations that strengthen free-free absorption, producing the bump in the SPH rate.}
    \label{FIG:fX}
\end{figure}

Next, we vary the X-ray efficiency $f_\text{X}$ from $0.01$ to $100$, with the impact of SPH shown in the third row of Figure~\ref{FIG:variations}. For $f_\text{X}=0.01$, SPH suppresses the global signal from $T_{21}=\SI{-2125}{mK}$ to $T_{21}=\SI{-738}{mK}$ (by $65\%$), while for $f_\text{X}=100$ the signal is much shallower and is suppressed from $T_{21}=\SI{-101}{mK}$ to $T_{21}=\SI{-49}{mK}$ (by $51\%$). The higher suppression for low values of $f_\text{X}$ is expected: late X-ray heating, which would give rise to deep signals in the absence of SPH, leaves SPH to dominate the heating budget for longer. However, even with the highest X-ray efficiency of $f_\text{X}=100$, SPH still suppresses the 21-cm signal by $\sim 50\%$ (as also shown in the top row of Figure~\ref{FIG:21cm_troughs_and_peaks}). This non-negligible suppression comes from two factors. First, although stronger X-rays heating means that it dominates the heating rate earlier (at $z \lesssim 25$ for $f_\text{X} = 100$, as shown in Figure~\ref{FIG:fX}), it also shifts the absorption trough to higher redshift (to $z \approx 20$ for $f_\text{X}=100$). At this early redshift, the cumulative heating from SPH (from $z_\text{inj}=50$ to $z\approx 20$) is still comparable to that of X-rays (from $z\approx 25$ to $z\approx 20$). Second, although the hotter gas weakens SPH ($\Gamma_\text{ff} \propto T_\text{K}^{-3/2}$), the increased X-ray efficiency leads to more ionizations in the IGM, which strengthens free-free absorption and thus SPH ($\Gamma_\text{ff} \propto x_\text{e}^2$). For example, the mean ionized fraction of the neutral IGM at $z \approx 20$ increases from $\approx 2\times10^{-4}$ for $f_\text{X}=1$ to $\approx 10^{-3}$ for $f_\text{X}=100$. As a result, despite the hotter gas, the SPH rate at $z \approx 20$ for $f_\text{X}=100$ is nearly an order of magnitude above that for $f_\text{X}=1$, which allows continued contribution from SPH at $z \lesssim 25$, even when the X-rays have become dominant.

Finally, we vary the ionizing efficiency $\zeta_\text{ion}$ from $5$ to $15$, corresponding to $\tau_\text{CMB} \approx 0.051$ to $0.076$. The one-phase IGM model is most sensitive to the reionization history as expected, halving the signal between $\zeta_\text{ion}=5$ and $\zeta_\text{ion}=15$ as higher $X_\text{e} = Q_\text{HII} + x_\text{e}$ provides more heating to the neutral IGM. In contrast, the effect of SPH is somewhat insensitive to the ionization history for the two-phase IGM models (with the suppression changing by a percentage point only), as shown in Figure~\ref{FIG:variations_IGM}. This is because $\zeta_\text{ion}$ directly controls $Q_\text{HII}$ and not $x_\text{e}$, and thus the SPH rate in the neutral IGM is not significantly affected. Nonetheless, the difference between the models with and without HII absorption becomes more pronounced for higher $\zeta_\text{ion}$, since the HII bubble filling fraction grows faster and depletes the radio background earlier, leaving fewer photons for SPH in the neutral IGM: the trough with HII absorption is $6\%$ deeper than without at $\zeta_\text{ion}=5$, and $13\%$ deeper at $\zeta_\text{ion}=15$.

\subsection{Comment on EDGES-like signals and radio excess inference}
\label{SUBSEC:EDGES}

In summary, for a synchrotron-like radio background and realistic treatment of the IGM accounting for HII bubble absorption, SPH suppresses the absorption trough by $\approx 1\%$ for $A_\text{rad} = 10^{-4}$, rising to $57\%$ for the fiducial $A_\text{rad} = 0.1$ and $89\%$ for $A_\text{rad} = 10$. The low-frequency cutoff has the largest effect: the suppression is negligible ($<0.5\%$) for $\nu_\text{inj,min} = \SI{100}{MHz}$, but reaches $86\%$ for $\nu_\text{inj,min} = \SI{1}{kHz}$, where the trough depth falls from $\SI{-889}{mK}$ to $\SI{-121}{mK}$ and the suppression has nearly converged. Weaker X-ray heating increases the suppression, from $51\%$ for $f_\text{X} = 100$ to $65\%$ for $f_\text{X} = 0.01$. In light of these results, it is crucial that inferences from the 21-cm signal account for SPH when modelling homogeneous radio excesses at high redshifts.

In particular, if the EDGES detection is treated as an upper limit on the trough depth, values of $A_\text{rad}$ previously ruled out for producing troughs deeper than EDGES (such as an ARCADE\,2\,/\,LWA\,1-like excess) can be reconciled with it for sufficiently low $\nu_\text{inj,min}$. Conversely, if the EDGES amplitude is taken at face value, the values of $A_\text{rad}$ inferred to explain it change once SPH is included, and for low enough $\nu_\text{inj,min}$ its depth may not be reached at all. This is true not just for models invoked to explain the EDGES detection \citep[e.g.][]{2018ApJ...858L..17F,2019MNRAS.486.1763F}, but also constraints from other experiments such as SARAS\,3 \citep[e.g.][]{2022NatAs...6.1473B,2024MNRAS.529..519G}, LOFAR \citep{2020MNRAS.498.4178M}, NenuFAR \citep[e.g.][]{2025MNRAS.542.2785M} and HERA \citep[e.g.][]{2026ApJ...998...33A}, which often include extreme radio models as part of their parameter spaces. For example, \citet{2022NatAs...6.1473B} employ a similar model to ours and disfavour $A_\text{r} \gtrsim 0.06$ with SARAS\,3 at 68\% confidence level. In our runs, SPH reduces the signal depth for $A_\text{rad} = 0.1$ from $\SI{-889}{mK}$ to smaller than $\SI{-200}{mK}$ for $\nu_\text{inj,min} \leq \SI{100}{kHz}$, making it broadly consistent with the SARAS\,3 data. Similarly, \citet{2024MNRAS.529..519G} consider a radio background sourced by superconducting cosmic strings whose spectrum is slightly steeper than the synchrotron-like background assumed in this work ($\nu^{-8/3}$ instead of $\nu^{-2.6}$). As a result, SPH would be just as important, if not more: their HERA bounds of $A_\text{rad} \gtrsim 0.01$ is a regime where the SPH suppresses the signal by $\gtrsim 31\%$ for $\nu_\text{inj,min} \lesssim \SI{1}{MHz}$\footnote{Note that this is not a definitive conclusion since cosmic strings inject photons continuously rather than at a single redshift, which is why their spectral index ($\nu^{-8/3}$) differs from the redshift evolution of $T_\text{rad}(\nu_{21})$ given by $B_\text{rad}=9/4$.}.

Nonetheless, our results rely on the strong assumption of a homogeneous synchrotron-like radio background that extends to high redshifts. We have not considered radio emissions from astrophysical sources in this work, which would differ significantly from the phenomenological model. Firstly, the radio background would be spatially inhomogeneous, tracking the star-formation rate density which becomes significant only at $z \lesssim 30$. This is in contrast to the phenomenological model, where most of the heating occurs between $z_\text{inj}=50$ and $z\sim 20$, giving SPH an early head start over astrophysical (i.e. X-ray and Lyman) heating. From the perspective the evolving spectral distortion (Equation~\ref{EQN:occupation_number_evolution}), this would amount to providing a gradual, continuous source compared to our quasi-instantaneous burst at $z_\text{inj}=50$. Secondly, synchrotron self-absorption and free-free absorption in the galaxies' own interstellar medium (ISM) would cause a turnover in the synchrotron spectrum, suppressing the low-end of the radio spectrum that drives SPH. Lastly, since bright galaxies provide both strong radio output and also ionize the IGM, they will sit inside HII bubbles that further attenuate their radio emissions. The SPH rate would therefore likely be reduced, and the suppression of the 21-cm signal less severe. We plan to explore this in future work; however, we note that astrophysical radio sources are difficult to reconcile with EDGES-like signals for other reasons. Reproducing an EDGES-like depth requires early galaxies to be far more radio-loud than present-day ones, so in order not to violate present-day radio observations, the radio emissions must be quenched below some $z_\text{cutoff}$ \citep[e.g.][]{2020MNRAS.499.5993R,2024ApJ...970L..25S} or be sourced by Pop~III galaxies that are quickly sterilized through stellar feedback \citep[e.g.][]{2022MNRAS.511.3657M}.

\section{Conclusions}
\label{SEC:conclusion}

In this work, we have explored soft-photon heating (SPH) of the IGM by an excess radio background, a mechanism recently shown by \citet{2023MNRAS.523.1908A} and \citet{2024MNRAS.534..738C} to be potentially important for the 21-cm signal from Cosmic Dawn and the Epoch of Reionization. We have implemented SPH in the 3D semi-numerical simulation code \simcode{}, improving upon these previous global treatments by accounting for the two-phase nature of the IGM: fully ionized HII bubbles act only as sinks for low-frequency photons, while the mostly neutral IGM is heated by SPH and produces the 21-cm signal. We model the radio background phenomenologically (Equation~\ref{EQN:Arad_model}), with a synchrotron-like spectrum ($B_\text{rad}=2.6$) of amplitude $A_\text{rad}$ and low-frequency cutoff $\nu_\text{inj,min}$, injected at $z_\text{inj}=50$, and compare the one-phase IGM assumption with two-phase models with and without HII absorption. Our main conclusions are as follows:
\begin{itemize}
    \item SPH strongly suppresses the 21-cm signal during Cosmic Dawn. For our fiducial model of $A_\text{rad}=0.1$ corresponding to $\sim 50\%$ of the ARCADE\,2\,/\,LWA\,1 excess, down to $\nu_\text{inj,min} = \SI{1}{MHz}$ and $f_\text{X}=1$, the global absorption trough is suppressed by 57\% (from $\SI{-889}{mK}$ to $\SI{-384}{mK}$). Similarly, the Ly$\alpha$ and X-ray peaks in the power spectrum are suppressed by $80\%$ (from $\SI{4291}{mK^2}$ to $\SI{854}{mK^2}$) and $78\%$ (from $\SI{5863}{mK^2}$ to $\SI{1317}{mK^2}$), respectively.

    \item Most of the SPH occurs at $z \gtrsim 20$, before the onset of significant astrophysical sources. $\nu_\text{inj,min}$ is thus the most important parameter for SPH since the lowest frequency photons are promptly absorbed at injection, instantaneously raising the IGM temperature floor during the Dark Ages. The suppression of the 21-cm signal increases from $<0.5\%$ for $\nu_\text{inj,min} = \SI{100}{MHz}$ to $86\%$ for $\nu_\text{inj,min} = \SI{1}{kHz}$, where the suppression nearly converges due to increasingly less energy in lower frequency photons.
    
    \item SPH also matters for all values of $f_\text{X}$, suppressing the 21-cm signal by $\sim 50\%$ even for $f_\text{X}=100$. Weak X-rays naturally allow for SPH to dominate for longer, while strong X-rays shift the trough to earlier times, when the heat accumulated from SPH is still comparable, and source extra ionizations that enhance SPH.
        
    \item Careful modelling of the two-phase IGM is necessary to accurately quantify the effect of SPH. A one-phase IGM overestimates the heating by more than an order of magnitude at $z\lesssim 20$, and suppresses the absorption trough by $97\%$ for our fiducial parameters, compared to the $57\%$ when neutral and ionized regions are treated separately. Absorption of radio photons inside HII bubbles leaves fewer photons to heat the neutral IGM, making the trough $\sim 10\%$ deeper for the fiducial parameters. This increases with higher bubble filling fraction (i.e. earlier start to reionization), or lower $\nu_\text{inj,min}$.

\end{itemize}
In conclusion, SPH is an important heating mechanism and must be accounted for when modelling the 21-cm signal in the presence of a homogeneous, synchrotron-like radio background. Since it can substantially weaken the signal, existing constraints on such backgrounds from global-signal and power-spectrum experiments (e.g. EDGES, SARAS\,3, HERA and NenuFAR), which neglect SPH, may be overly restrictive. For arbitrarily low $\nu_\text{inj,min}$, the constraints can weaken dramatically. This is, however, contingent on the kind of radio background explored here. In the future, we plan to extend our model to include inhomogeneous radio backgrounds sourced by galaxies where this can be varied and tested. This natural extension would enable future works to incorporate SPH in physically motivated astrophysical scenarios.

\section*{Acknowledgements}

This work was supported by World Premier International Research Center Initiative (WPI), MEXT, Japan. BC was supported by an NSERC Banting Fellowship, as well as the Simons Foundation (Grant Number 929255). SCV acknowledges support from the Institute of Astronomy Summer Internship Programme during this project.

We thank Rennan Barkana for his fundamental contributions to 21cmSPACE development, as well as Jens Chluba for helpful discussions at various points in the project. The simulations and analysis were performed under DiRAC project number APP89872 using the DiRAC@Durham facility managed by the Institute for Computational Cosmology on behalf of the STFC DiRAC HPC Facility (www.dirac.ac.uk). 

Claude Opus 5.5 was used to assist with verification of the implemented code and plotting results. Responsibility for the final manuscript and the scientific discussions therein lie entirely with the authors.

\section*{Data Availability}

The $49$ simulations performed using \simcode{} in this work, and all the data underlying the figures/analysis are available upon reasonable request to the corresponding author.


\bibliographystyle{mnras}
\bibliography{Radio_SPH_pheno}

@ARTICLE{1952AJ.....57R..31W,
       author = {{Wouthuysen}, S.~A.},
        title = "{On the excitation mechanism of the 21-cm (radio-frequency) interstellar hydrogen emission line.}",
      journal = {\aj},
         year = 1952,
        month = jan,
       volume = {57},
        pages = {31-32},
          doi = {10.1086/106661},
       adsurl = {https://ui.adsabs.harvard.edu/abs/1952AJ.....57R..31W}
}

@ARTICLE{2024PhRvD.109l1301C,
       author = {{Cyr}, Bryce and {Chluba}, Jens and {Acharya}, Sandeep Kumar},
        title = "{Cosmic string solution to the radio synchrotron background}",
      journal = {\prd},
         year = 2024,
        month = jun,
       volume = {109},
       number = {12},
          eid = {L121301},
        pages = {L121301},
          doi = {10.1103/PhysRevD.109.L121301},
archivePrefix = {arXiv},
       eprint = {2308.03512},
 primaryClass = {astro-ph.CO},
       adsurl = {https://scixplorer.org/abs/2024PhRvD.109l1301C}
}

@ARTICLE{1956ApJ...124..542P,
       author = {{Purcell}, Edward M. and {Field}, George B.},
        title = "{Influence of Collisions upon Population of Hyperfine States in Hydrogen.}",
      journal = {\apj},
         year = 1956,
        month = nov,
       volume = {124},
        pages = {542},
          doi = {10.1086/146259},
       adsurl = {https://ui.adsabs.harvard.edu/abs/1956ApJ...124..542P}
}

@ARTICLE{1958PIRE...46..240F,
       author = {{Field}, George B.},
        title = "{Excitation of the Hydrogen 21-CM Line}",
      journal = {Proceedings of the IRE},
         year = 1958,
        month = jan,
       volume = {46},
        pages = {240-250},
          doi = {10.1109/JRPROC.1958.286741},
       adsurl = {https://ui.adsabs.harvard.edu/abs/1958PIRE...46..240F}
}

@ARTICLE{1959ApJ...129..536F,
       author = {{Field}, George B.},
        title = "{The Spin Temperature of Intergalactic Neutral Hydrogen.}",
      journal = {\apj},
         year = 1959,
        month = may,
       volume = {129},
        pages = {536},
          doi = {10.1086/146653},
       adsurl = {https://ui.adsabs.harvard.edu/abs/1959ApJ...129..536F}
}

@ARTICLE{1979MNRAS.188..791H,
       author = {{Hogan}, C.~J. and {Rees}, M.~J.},
        title = "{Spectral appearance of non-uniform gas at high z.}",
      journal = {\mnras},
         year = 1979,
        month = sep,
       volume = {188},
        pages = {791-798},
          doi = {10.1093/mnras/188.4.791},
       adsurl = {https://ui.adsabs.harvard.edu/abs/1979MNRAS.188..791H}
}

@ARTICLE{1997ApJ...475..429M,
       author = {{Madau}, Piero and {Meiksin}, Avery and {Rees}, Martin J.},
        title = "{21 Centimeter Tomography of the Intergalactic Medium at High Redshift}",
      journal = {\apj},
         year = 1997,
        month = feb,
       volume = {475},
       number = {2},
        pages = {429-444},
          doi = {10.1086/303549},
archivePrefix = {arXiv},
       eprint = {astro-ph/9608010},
 primaryClass = {astro-ph},
       adsurl = {https://ui.adsabs.harvard.edu/abs/1997ApJ...475..429M}
}

@ARTICLE{2001ApJ...548..509M,
       author = {{Machacek}, Marie E. and {Bryan}, Greg L. and {Abel}, Tom},
        title = "{Simulations of Pregalactic Structure Formation with Radiative Feedback}",
      journal = {\apj},
         year = 2001,
        month = feb,
       volume = {548},
       number = {2},
        pages = {509-521},
          doi = {10.1086/319014},
archivePrefix = {arXiv},
       eprint = {astro-ph/0007198},
 primaryClass = {astro-ph},
       adsurl = {https://ui.adsabs.harvard.edu/abs/2001ApJ...548..509M}
}

@ARTICLE{2004ApJ...613....1F,
       author = {{Furlanetto}, Steven R. and {Zaldarriaga}, Matias and {Hernquist}, Lars},
        title = "{The Growth of H II Regions During Reionization}",
      journal = {\apj},
         year = 2004,
        month = sep,
       volume = {613},
       number = {1},
        pages = {1-15},
          doi = {10.1086/423025},
archivePrefix = {arXiv},
       eprint = {astro-ph/0403697},
 primaryClass = {astro-ph},
       adsurl = {https://ui.adsabs.harvard.edu/abs/2004ApJ...613....1F}
}

@ARTICLE{2005ApJ...622.1356Z,
       author = {{Zygelman}, B.},
        title = "{Hyperfine Level-changing Collisions of Hydrogen Atoms and Tomography of the Dark Age Universe}",
      journal = {\apj},
         year = 2005,
        month = apr,
       volume = {622},
       number = {2},
        pages = {1356-1362},
          doi = {10.1086/427682},
       adsurl = {https://ui.adsabs.harvard.edu/abs/2005ApJ...622.1356Z}
}

@ARTICLE{2005ApJ...626....1B,
       author = {{Barkana}, Rennan and {Loeb}, Abraham},
        title = "{Detecting the Earliest Galaxies through Two New Sources of 21 Centimeter Fluctuations}",
      journal = {\apj},
         year = 2005,
        month = jun,
       volume = {626},
       number = {1},
        pages = {1-11},
          doi = {10.1086/429954},
archivePrefix = {arXiv},
       eprint = {astro-ph/0410129},
 primaryClass = {astro-ph},
       adsurl = {https://ui.adsabs.harvard.edu/abs/2005ApJ...626....1B}
}

@ARTICLE{2006PhR...433..181F,
       author = {{Furlanetto}, Steven R. and {Oh}, S. Peng and {Briggs}, Frank H.},
        title = "{Cosmology at low frequencies: The 21 cm transition and the high-redshift Universe}",
      journal = {\physrep},
         year = 2006,
        month = oct,
       volume = {433},
       number = {4-6},
        pages = {181-301},
          doi = {10.1016/j.physrep.2006.08.002},
archivePrefix = {arXiv},
       eprint = {astro-ph/0608032},
 primaryClass = {astro-ph},
       adsurl = {https://ui.adsabs.harvard.edu/abs/2006PhR...433..181F}
}

@ARTICLE{2010PhRvD..82h3520T,
       author = {{Tseliakhovich}, Dmitriy and {Hirata}, Christopher},
        title = "{Relative velocity of dark matter and baryonic fluids and the formation of the first structures}",
      journal = {\prd},
         year = 2010,
        month = oct,
       volume = {82},
       number = {8},
          eid = {083520},
        pages = {083520},
          doi = {10.1103/PhysRevD.82.083520},
archivePrefix = {arXiv},
       eprint = {1005.2416},
 primaryClass = {astro-ph.CO},
       adsurl = {https://ui.adsabs.harvard.edu/abs/2010PhRvD..82h3520T}
}

@ARTICLE{2011ApJ...734....5F,
       author = {{Fixsen}, D.~J. and {Kogut}, A. and {Levin}, S. and {Limon}, M. and {Lubin}, P. and {Mirel}, P. and {Seiffert}, M. and {Singal}, J. and {Wollack}, E. and {Villela}, T. and {Wuensche}, C.~A.},
        title = "{ARCADE 2 Measurement of the Absolute Sky Brightness at 3-90 GHz}",
      journal = {\apj},
         year = 2011,
        month = jun,
       volume = {734},
       number = {1},
          eid = {5},
        pages = {5},
          doi = {10.1088/0004-637X/734/1/5},
archivePrefix = {arXiv},
       eprint = {0901.0555},
 primaryClass = {astro-ph.CO},
       adsurl = {https://ui.adsabs.harvard.edu/abs/2011ApJ...734....5F}
}

@software{2011ascl.soft02026L,
       author = {{Lewis}, Antony and {Challinor}, Anthony},
        title = "{CAMB: Code for Anisotropies in the Microwave Background}",
 howpublished = {Astrophysics Source Code Library, record ascl:1102.026},
         year = 2011,
        month = feb,
          eid = {ascl:1102.026},
archivePrefix = {ascl},
       eprint = {1102.026},
       adsurl = {https://ui.adsabs.harvard.edu/abs/2011ascl.soft02026L}
}

@software{2011ascl.soft06026S,
       author = {{Seager}, Sara and {Sasselov}, Dimitar D. and {Scott}, Douglas},
        title = "{RECFAST: Calculate the Recombination History of the Universe}",
 howpublished = {Astrophysics Source Code Library, record ascl:1106.026},
         year = 2011,
        month = jun,
          eid = {ascl:1106.026},
archivePrefix = {ascl},
       eprint = {1106.026},
       adsurl = {https://ui.adsabs.harvard.edu/abs/2011ascl.soft06026S}
}

@ARTICLE{2011MNRAS.411..955M,
       author = {{Mesinger}, Andrei and {Furlanetto}, Steven and {Cen}, Renyue},
        title = "{21CMFAST: a fast, seminumerical simulation of the high-redshift 21-cm signal}",
      journal = {\mnras},
         year = 2011,
        month = feb,
       volume = {411},
       number = {2},
        pages = {955-972},
          doi = {10.1111/j.1365-2966.2010.17731.x},
archivePrefix = {arXiv},
       eprint = {1003.3878},
 primaryClass = {astro-ph.CO},
       adsurl = {https://ui.adsabs.harvard.edu/abs/2011MNRAS.411..955M}
}

@ARTICLE{2011MNRAS.418..906T,
       author = {{Tseliakhovich}, Dmitriy and {Barkana}, Rennan and {Hirata}, Christopher M.},
        title = "{Suppression and spatial variation of early galaxies and minihaloes}",
      journal = {\mnras},
         year = 2011,
        month = dec,
       volume = {418},
       number = {2},
        pages = {906-915},
          doi = {10.1111/j.1365-2966.2011.19541.x},
archivePrefix = {arXiv},
       eprint = {1012.2574},
 primaryClass = {astro-ph.CO},
       adsurl = {https://ui.adsabs.harvard.edu/abs/2011MNRAS.418..906T}
}

@BOOK{2011piim.book.....D,
       author = {{Draine}, Bruce T.},
        title = "{Physics of the Interstellar and Intergalactic Medium}",
         year = 2011,
       adsurl = {https://ui.adsabs.harvard.edu/abs/2011piim.book.....D}
}

@ARTICLE{2012MNRAS.424.1335F,
       author = {{Fialkov}, Anastasia and {Barkana}, Rennan and {Tseliakhovich}, Dmitriy and {Hirata}, Christopher M.},
        title = "{Impact of the relative motion between the dark matter and baryons on the first stars: semi-analytical modelling}",
      journal = {\mnras},
         year = 2012,
        month = aug,
       volume = {424},
       number = {2},
        pages = {1335-1345},
          doi = {10.1111/j.1365-2966.2012.21318.x},
archivePrefix = {arXiv},
       eprint = {1110.2111},
 primaryClass = {astro-ph.CO},
       adsurl = {https://ui.adsabs.harvard.edu/abs/2012MNRAS.424.1335F}
}

@ARTICLE{2012Natur.487...70V,
       author = {{Visbal}, Eli and {Barkana}, Rennan and {Fialkov}, Anastasia and {Tseliakhovich}, Dmitriy and {Hirata}, Christopher M.},
        title = "{The signature of the first stars in atomic hydrogen at redshift 20}",
      journal = {\nat},
         year = 2012,
        month = jul,
       volume = {487},
       number = {7405},
        pages = {70-73},
          doi = {10.1038/nature11177},
archivePrefix = {arXiv},
       eprint = {1201.1005},
 primaryClass = {astro-ph.CO},
       adsurl = {https://ui.adsabs.harvard.edu/abs/2012Natur.487...70V}
}

@ARTICLE{2012RPPh...75h6901P,
       author = {{Pritchard}, Jonathan R. and {Loeb}, Abraham},
        title = "{21 cm cosmology in the 21st century}",
      journal = {Reports on Progress in Physics},
         year = 2012,
        month = aug,
       volume = {75},
       number = {8},
          eid = {086901},
        pages = {086901},
          doi = {10.1088/0034-4885/75/8/086901},
archivePrefix = {arXiv},
       eprint = {1109.6012},
 primaryClass = {astro-ph.CO},
       adsurl = {https://ui.adsabs.harvard.edu/abs/2012RPPh...75h6901P}
}

@ARTICLE{2013ApJ...776L..31F,
       author = {{Fragos}, T. and {Lehmer}, B.~D. and {Naoz}, S. and {Zezas}, A. and {Basu-Zych}, A.},
        title = "{Energy Feedback from X-Ray Binaries in the Early Universe}",
      journal = {\apjl},
         year = 2013,
        month = oct,
       volume = {776},
       number = {2},
          eid = {L31},
        pages = {L31},
          doi = {10.1088/2041-8205/776/2/L31},
archivePrefix = {arXiv},
       eprint = {1306.1405},
 primaryClass = {astro-ph.CO},
       adsurl = {https://ui.adsabs.harvard.edu/abs/2013ApJ...776L..31F}
}

@ARTICLE{2013MNRAS.432.2909F,
       author = {{Fialkov}, Anastasia and {Barkana}, Rennan and {Visbal}, Eli and {Tseliakhovich}, Dmitriy and {Hirata}, Christopher M.},
        title = "{The 21-cm signature of the first stars during the Lyman-Werner feedback era}",
      journal = {\mnras},
         year = 2013,
        month = jul,
       volume = {432},
       number = {4},
        pages = {2909-2916},
          doi = {10.1093/mnras/stt650},
archivePrefix = {arXiv},
       eprint = {1212.0513},
 primaryClass = {astro-ph.CO},
       adsurl = {https://ui.adsabs.harvard.edu/abs/2013MNRAS.432.2909F}
}

@ARTICLE{2013MNRAS.432.3340S,
       author = {{Sobacchi}, Emanuele and {Mesinger}, Andrei},
        title = "{How does radiative feedback from an ultraviolet background impact reionization?}",
      journal = {\mnras},
         year = 2013,
        month = jul,
       volume = {432},
       number = {4},
        pages = {3340-3348},
          doi = {10.1093/mnras/stt693},
archivePrefix = {arXiv},
       eprint = {1301.6781},
 primaryClass = {astro-ph.CO},
       adsurl = {https://ui.adsabs.harvard.edu/abs/2013MNRAS.432.3340S}
}

@ARTICLE{2014A&A...571A..16P,
       author = {{Planck Collaboration} and {Ade}, P.~A.~R. and {Aghanim}, N. and {Armitage-Caplan}, C. and {Arnaud}, M. and {Ashdown}, M. and {Atrio-Barandela}, F. and {Aumont}, J. and {Baccigalupi}, C. and {Banday}, A.~J. and {Barreiro}, R.~B. and {Bartlett}, J.~G. and {Battaner}, E. and {Benabed}, K. and {Beno{\^\i}t}, A. and {Benoit-L{\'e}vy}, A. and {Bernard}, J.-P. and {Bersanelli}, M. and {Bielewicz}, P. and {Bobin}, J. and {Bock}, J.~J. and {Bonaldi}, A. and {Bond}, J.~R. and {Borrill}, J. and {Bouchet}, F.~R. and {Bridges}, M. and {Bucher}, M. and {Burigana}, C. and {Butler}, R.~C. and {Calabrese}, E. and {Cappellini}, B. and {Cardoso}, J.-F. and {Catalano}, A. and {Challinor}, A. and {Chamballu}, A. and {Chary}, R.-R. and {Chen}, X. and {Chiang}, H.~C. and {Chiang}, L.-Y. and {Christensen}, P.~R. and {Church}, S. and {Clements}, D.~L. and {Colombi}, S. and {Colombo}, L.~P.~L. and {Couchot}, F. and {Coulais}, A. and {Crill}, B.~P. and {Curto}, A. and {Cuttaia}, F. and {Danese}, L. and {Davies}, R.~D. and {Davis}, R.~J. and {de Bernardis}, P. and {de Rosa}, A. and {de Zotti}, G. and {Delabrouille}, J. and {Delouis}, J.-M. and {D{\'e}sert}, F.-X. and {Dickinson}, C. and {Diego}, J.~M. and {Dolag}, K. and {Dole}, H. and {Donzelli}, S. and {Dor{\'e}}, O. and {Douspis}, M. and {Dunkley}, J. and {Dupac}, X. and {Efstathiou}, G. and {Elsner}, F. and {En{\ss}lin}, T.~A. and {Eriksen}, H.~K. and {Finelli}, F. and {Forni}, O. and {Frailis}, M. and {Fraisse}, A.~A. and {Franceschi}, E. and {Gaier}, T.~C. and {Galeotta}, S. and {Galli}, S. and {Ganga}, K. and {Giard}, M. and {Giardino}, G. and {Giraud-H{\'e}raud}, Y. and {Gjerl{\o}w}, E. and {Gonz{\'a}lez-Nuevo}, J. and {G{\'o}rski}, K.~M. and {Gratton}, S. and {Gregorio}, A. and {Gruppuso}, A. and {Gudmundsson}, J.~E. and {Haissinski}, J. and {Hamann}, J. and {Hansen}, F.~K. and {Hanson}, D. and {Harrison}, D. and {Henrot-Versill{\'e}}, S. and {Hern{\'a}ndez-Monteagudo}, C. and {Herranz}, D. and {Hildebrandt}, S.~R. and {Hivon}, E. and {Hobson}, M. and {Holmes}, W.~A. and {Hornstrup}, A. and {Hou}, Z. and {Hovest}, W. and {Huffenberger}, K.~M. and {Jaffe}, A.~H. and {Jaffe}, T.~R. and {Jewell}, J. and {Jones}, W.~C. and {Juvela}, M. and {Keih{\"a}nen}, E. and {Keskitalo}, R. and {Kisner}, T.~S. and {Kneissl}, R. and {Knoche}, J. and {Knox}, L. and {Kunz}, M. and {Kurki-Suonio}, H. and {Lagache}, G. and {L{\"a}hteenm{\"a}ki}, A. and {Lamarre}, J.-M. and {Lasenby}, A. and {Lattanzi}, M. and {Laureijs}, R.~J. and {Lawrence}, C.~R. and {Leach}, S. and {Leahy}, J.~P. and {Leonardi}, R. and {Le{\'o}n-Tavares}, J. and {Lesgourgues}, J. and {Lewis}, A. and {Liguori}, M. and {Lilje}, P.~B. and {Linden-V{\o}rnle}, M. and {L{\'o}pez-Caniego}, M. and {Lubin}, P.~M. and {Mac{\'\i}as-P{\'e}rez}, J.~F. and {Maffei}, B. and {Maino}, D. and {Mandolesi}, N. and {Maris}, M. and {Marshall}, D.~J. and {Martin}, P.~G. and {Mart{\'\i}nez-Gonz{\'a}lez}, E. and {Masi}, S. and {Massardi}, M. and {Matarrese}, S. and {Matthai}, F. and {Mazzotta}, P. and {Meinhold}, P.~R. and {Melchiorri}, A. and {Melin}, J.-B. and {Mendes}, L. and {Menegoni}, E. and {Mennella}, A. and {Migliaccio}, M. and {Millea}, M. and {Mitra}, S. and {Miville-Desch{\^e}nes}, M.-A. and {Moneti}, A. and {Montier}, L. and {Morgante}, G. and {Mortlock}, D. and {Moss}, A. and {Munshi}, D. and {Murphy}, J.~A. and {Naselsky}, P. and {Nati}, F. and {Natoli}, P. and {Netterfield}, C.~B. and {N{\o}rgaard-Nielsen}, H.~U. and {Noviello}, F. and {Novikov}, D. and {Novikov}, I. and {O'Dwyer}, I.~J. and {Osborne}, S. and {Oxborrow}, C.~A. and {Paci}, F. and {Pagano}, L. and {Pajot}, F. and {Paladini}, R. and {Paoletti}, D. and {Partridge}, B. and {Pasian}, F. and {Patanchon}, G. and {Pearson}, D. and {Pearson}, T.~J. and {Peiris}, H.~V. and {Perdereau}, O. and {Perotto}, L. and {Perrotta}, F. and {Pettorino}, V. and {Piacentini}, F. and {Piat}, M. and {Pierpaoli}, E. and {Pietrobon}, D. and {Plaszczynski}, S. and {Platania}, P. and {Pointecouteau}, E.},
        title = "{Planck 2013 results. XVI. Cosmological parameters}",
      journal = {\aap},
         year = 2014,
        month = nov,
       volume = {571},
          eid = {A16},
        pages = {A16},
          doi = {10.1051/0004-6361/201321591},
archivePrefix = {arXiv},
       eprint = {1303.5076},
 primaryClass = {astro-ph.CO},
       adsurl = {https://ui.adsabs.harvard.edu/abs/2014A&A...571A..16P}
}

@ARTICLE{2014MNRAS.437L..36F,
       author = {{Fialkov}, Anastasia and {Barkana}, Rennan and {Pinhas}, Arazi and {Visbal}, Eli},
        title = "{Complete history of the observable 21 cm signal from the first stars during the pre-reionization era}",
      journal = {\mnras},
         year = 2014,
        month = jan,
       volume = {437},
       number = {1},
        pages = {L36-L40},
          doi = {10.1093/mnrasl/slt135},
archivePrefix = {arXiv},
       eprint = {1306.2354},
 primaryClass = {astro-ph.CO},
       adsurl = {https://ui.adsabs.harvard.edu/abs/2014MNRAS.437L..36F}
}

@ARTICLE{2014Natur.506..197F,
       author = {{Fialkov}, Anastasia and {Barkana}, Rennan and {Visbal}, Eli},
        title = "{The observable signature of late heating of the Universe during cosmic reionization}",
      journal = {\nat},
         year = 2014,
        month = feb,
       volume = {506},
       number = {7487},
        pages = {197-199},
          doi = {10.1038/nature12999},
archivePrefix = {arXiv},
       eprint = {1402.0940},
 primaryClass = {astro-ph.CO},
       adsurl = {https://ui.adsabs.harvard.edu/abs/2014Natur.506..197F}
}

@ARTICLE{2015MNRAS.451.2244C,
       author = {{Chluba}, Jens and {Paoletti}, D. and {Finelli}, F. and {Rubi{\~n}o-Mart{\'\i}n}, J.~A.},
        title = "{Effect of primordial magnetic fields on the ionization history}",
      journal = {\mnras},
         year = 2015,
        month = aug,
       volume = {451},
       number = {2},
        pages = {2244-2250},
          doi = {10.1093/mnras/stv1096},
archivePrefix = {arXiv},
       eprint = {1503.04827},
 primaryClass = {astro-ph.CO},
       adsurl = {https://scixplorer.org/abs/2015MNRAS.451.2244C}
}

@ARTICLE{2016MNRAS.459L..90C,
       author = {{Cohen}, Aviad and {Fialkov}, Anastasia and {Barkana}, Rennan},
        title = "{The 21-cm BAO signature of enriched low-mass galaxies during cosmic reionization}",
      journal = {\mnras},
         year = 2016,
        month = jun,
       volume = {459},
       number = {1},
        pages = {L90-L94},
          doi = {10.1093/mnrasl/slw047},
archivePrefix = {arXiv},
       eprint = {1508.04138},
 primaryClass = {astro-ph.CO},
       adsurl = {https://ui.adsabs.harvard.edu/abs/2016MNRAS.459L..90C}
}

@ARTICLE{2018ApJ...858L...9D,
       author = {{Dowell}, Jayce and {Taylor}, Greg B.},
        title = "{The Radio Background below 100 MHz}",
      journal = {\apjl},
         year = 2018,
        month = may,
       volume = {858},
       number = {1},
          eid = {L9},
        pages = {L9},
          doi = {10.3847/2041-8213/aabf86},
archivePrefix = {arXiv},
       eprint = {1804.08581},
 primaryClass = {astro-ph.CO},
       adsurl = {https://ui.adsabs.harvard.edu/abs/2018ApJ...858L...9D}
}

@ARTICLE{2018ApJ...858L..17F,
       author = {{Feng}, Chang and {Holder}, Gilbert},
        title = "{Enhanced Global Signal of Neutral Hydrogen Due to Excess Radiation at Cosmic Dawn}",
      journal = {\apjl},
         year = 2018,
        month = may,
       volume = {858},
       number = {2},
          eid = {L17},
        pages = {L17},
          doi = {10.3847/2041-8213/aac0fe},
archivePrefix = {arXiv},
       eprint = {1802.07432},
 primaryClass = {astro-ph.CO},
       adsurl = {https://ui.adsabs.harvard.edu/abs/2018ApJ...858L..17F}
}

@ARTICLE{2018ApJ...868...63E,
       author = {{Ewall-Wice}, A. and {Chang}, T.-C. and {Lazio}, J. and {Dor{\'e}}, O. and {Seiffert}, M. and {Monsalve}, R.~A.},
        title = "{Modeling the Radio Background from the First Black Holes at Cosmic Dawn: Implications for the 21 cm Absorption Amplitude}",
      journal = {\apj},
         year = 2018,
        month = nov,
       volume = {868},
       number = {1},
          eid = {63},
        pages = {63},
          doi = {10.3847/1538-4357/aae51d},
archivePrefix = {arXiv},
       eprint = {1803.01815},
 primaryClass = {astro-ph.CO},
       adsurl = {https://ui.adsabs.harvard.edu/abs/2018ApJ...868...63E}
}

@ARTICLE{2018Natur.555...67B,
       author = {{Bowman}, Judd D. and {Rogers}, Alan E.~E. and {Monsalve}, Raul A. and {Mozdzen}, Thomas J. and {Mahesh}, Nivedita},
        title = "{An absorption profile centred at 78 megahertz in the sky-averaged spectrum}",
      journal = {\nat},
         year = 2018,
        month = mar,
       volume = {555},
       number = {7694},
        pages = {67-70},
          doi = {10.1038/nature25792},
archivePrefix = {arXiv},
       eprint = {1810.05912},
 primaryClass = {astro-ph.CO},
       adsurl = {https://ui.adsabs.harvard.edu/abs/2018Natur.555...67B}
}

@ARTICLE{2018Natur.564E..32H,
       author = {{Hills}, Richard and {Kulkarni}, Girish and {Meerburg}, P. Daniel and {Puchwein}, Ewald},
        title = "{Concerns about modelling of the EDGES data}",
      journal = {\nat},
         year = 2018,
        month = dec,
       volume = {564},
       number = {7736},
        pages = {E32-E34},
          doi = {10.1038/s41586-018-0796-5},
archivePrefix = {arXiv},
       eprint = {1805.01421},
 primaryClass = {astro-ph.CO},
       adsurl = {https://ui.adsabs.harvard.edu/abs/2018Natur.564E..32H}
}

@ARTICLE{2018PhLB..785..159F,
       author = {{Fraser}, Sean and {Hektor}, Andi and {H{\"u}tsi}, Gert and {Kannike}, Kristjan and {Marzo}, Carlo and {Marzola}, Luca and {Racioppi}, Antonio and {Raidal}, Martti and {Spethmann}, Christian and {Vaskonen}, Ville and {Veerm{\"a}e}, Hardi},
        title = "{The EDGES 21 cm anomaly and properties of dark matter}",
      journal = {Physics Letters B},
         year = 2018,
        month = oct,
       volume = {785},
        pages = {159-164},
          doi = {10.1016/j.physletb.2018.08.035},
archivePrefix = {arXiv},
       eprint = {1803.03245},
 primaryClass = {hep-ph},
       adsurl = {https://ui.adsabs.harvard.edu/abs/2018PhLB..785..159F}
}

@ARTICLE{2018PhRvD..98j3503Y,
       author = {{Yang}, Yupeng},
        title = "{Contributions of dark matter annihilation to the global 21 cm spectrum observed by the EDGES experiment}",
      journal = {\prd},
         year = 2018,
        month = nov,
       volume = {98},
       number = {10},
          eid = {103503},
        pages = {103503},
          doi = {10.1103/PhysRevD.98.103503},
archivePrefix = {arXiv},
       eprint = {1803.05803},
 primaryClass = {astro-ph.CO},
       adsurl = {https://ui.adsabs.harvard.edu/abs/2018PhRvD..98j3503Y}
}

@ARTICLE{2018PhRvD..98j3513V,
       author = {{Venumadhav}, Tejaswi and {Dai}, Liang and {Kaurov}, Alexander and {Zaldarriaga}, Matias},
        title = "{Heating of the intergalactic medium by the cosmic microwave background during cosmic dawn}",
      journal = {\prd},
         year = 2018,
        month = nov,
       volume = {98},
       number = {10},
          eid = {103513},
        pages = {103513},
          doi = {10.1103/PhysRevD.98.103513},
archivePrefix = {arXiv},
       eprint = {1804.02406},
 primaryClass = {astro-ph.CO},
       adsurl = {https://ui.adsabs.harvard.edu/abs/2018PhRvD..98j3513V}
}

@ARTICLE{2018PhRvL.121c1103P,
       author = {{Pospelov}, Maxim and {Pradler}, Josef and {Ruderman}, Joshua T. and {Urbano}, Alfredo},
        title = "{Room for New Physics in the Rayleigh-Jeans Tail of the Cosmic Microwave Background}",
      journal = {\prl},
         year = 2018,
        month = jul,
       volume = {121},
       number = {3},
          eid = {031103},
        pages = {031103},
          doi = {10.1103/PhysRevLett.121.031103},
archivePrefix = {arXiv},
       eprint = {1803.07048},
 primaryClass = {hep-ph},
       adsurl = {https://ui.adsabs.harvard.edu/abs/2018PhRvL.121c1103P}
}

@ARTICLE{2019ApJ...874..153B,
       author = {{Bradley}, Richard F. and {Tauscher}, Keith and {Rapetti}, David and {Burns}, Jack O.},
        title = "{A Ground Plane Artifact that Induces an Absorption Profile in Averaged Spectra from Global 21 cm Measurements, with Possible Application to EDGES}",
      journal = {\apj},
         year = 2019,
        month = apr,
       volume = {874},
       number = {2},
          eid = {153},
        pages = {153},
          doi = {10.3847/1538-4357/ab0d8b},
archivePrefix = {arXiv},
       eprint = {1810.09015},
 primaryClass = {astro-ph.IM},
       adsurl = {https://ui.adsabs.harvard.edu/abs/2019ApJ...874..153B}
}

@ARTICLE{2019ApJ...880...26S,
       author = {{Singh}, Saurabh and {Subrahmanyan}, Ravi},
        title = "{The Redshifted 21 cm Signal in the EDGES Low-band Spectrum}",
      journal = {\apj},
         year = 2019,
        month = jul,
       volume = {880},
       number = {1},
          eid = {26},
        pages = {26},
          doi = {10.3847/1538-4357/ab2879},
archivePrefix = {arXiv},
       eprint = {1903.04540},
 primaryClass = {astro-ph.CO},
       adsurl = {https://ui.adsabs.harvard.edu/abs/2019ApJ...880...26S}
}

@BOOK{2019cosm.book.....M,
       author = {{Mesinger}, Andrei},
        title = "{The Cosmic 21-cm Revolution; Charting the first billion years of our universe}",
         year = 2019,
          doi = {10.1088/2514-3433/ab4a73},
       adsurl = {https://ui.adsabs.harvard.edu/abs/2019cosm.book.....M}
}

@ARTICLE{2019JCAP...09..009B,
       author = {{Brandenberger}, Robert and {Cyr}, Bryce and {Shi}, Rui},
        title = "{Constraints on superconducting cosmic strings from the global 21-cm signal before reionization}",
      journal = {\jcap},
         year = 2019,
        month = sep,
       volume = {2019},
       number = {9},
          eid = {009},
        pages = {009},
          doi = {10.1088/1475-7516/2019/09/009},
archivePrefix = {arXiv},
       eprint = {1902.08282},
 primaryClass = {astro-ph.CO},
       adsurl = {https://ui.adsabs.harvard.edu/abs/2019JCAP...09..009B}
}

@ARTICLE{2019MNRAS.483.1980M,
       author = {{Mirocha}, Jordan and {Furlanetto}, Steven R.},
        title = "{What does the first highly redshifted 21-cm detection tell us about early galaxies?}",
      journal = {\mnras},
         year = 2019,
        month = feb,
       volume = {483},
       number = {2},
        pages = {1980-1992},
          doi = {10.1093/mnras/sty3260},
archivePrefix = {arXiv},
       eprint = {1803.03272},
 primaryClass = {astro-ph.GA},
       adsurl = {https://ui.adsabs.harvard.edu/abs/2019MNRAS.483.1980M}
}

@ARTICLE{2019MNRAS.486.1763F,
       author = {{Fialkov}, Anastasia and {Barkana}, Rennan},
        title = "{Signature of excess radio background in the 21-cm global signal and power spectrum}",
      journal = {\mnras},
         year = 2019,
        month = jun,
       volume = {486},
       number = {2},
        pages = {1763-1773},
          doi = {10.1093/mnras/stz873},
archivePrefix = {arXiv},
       eprint = {1902.02438},
 primaryClass = {astro-ph.CO},
       adsurl = {https://ui.adsabs.harvard.edu/abs/2019MNRAS.486.1763F}
}

@ARTICLE{2020MNRAS.492...22S,
       author = {{Sims}, Peter H. and {Pober}, Jonathan C.},
        title = "{Testing for calibration systematics in the EDGES low-band data using Bayesian model selection}",
      journal = {\mnras},
         year = 2020,
        month = feb,
       volume = {492},
       number = {1},
        pages = {22-38},
          doi = {10.1093/mnras/stz3388},
archivePrefix = {arXiv},
       eprint = {1910.03165},
 primaryClass = {astro-ph.CO},
       adsurl = {https://ui.adsabs.harvard.edu/abs/2020MNRAS.492...22S}
}

@ARTICLE{2020MNRAS.492.6086E,
       author = {{Ewall-Wice}, Aaron and {Chang}, Tzu-Ching and {Lazio}, T. Joseph W.},
        title = "{The Radio Scream from black holes at Cosmic Dawn: a semi-analytic model for the impact of radio-loud black holes on the 21 cm global signal}",
      journal = {\mnras},
         year = 2020,
        month = mar,
       volume = {492},
       number = {4},
        pages = {6086-6104},
          doi = {10.1093/mnras/stz3501},
archivePrefix = {arXiv},
       eprint = {1903.06788},
 primaryClass = {astro-ph.GA},
       adsurl = {https://ui.adsabs.harvard.edu/abs/2020MNRAS.492.6086E}
}

@ARTICLE{2020MNRAS.499.5993R,
       author = {{Reis}, Itamar and {Fialkov}, Anastasia and {Barkana}, Rennan},
        title = "{High-redshift radio galaxies: a potential new source of 21-cm fluctuations}",
      journal = {\mnras},
         year = 2020,
        month = dec,
       volume = {499},
       number = {4},
        pages = {5993-6008},
          doi = {10.1093/mnras/staa3091},
archivePrefix = {arXiv},
       eprint = {2008.04315},
 primaryClass = {astro-ph.CO},
       adsurl = {https://ui.adsabs.harvard.edu/abs/2020MNRAS.499.5993R}
}

@ARTICLE{2021MNRAS.506.5479R,
       author = {{Reis}, Itamar and {Fialkov}, Anastasia and {Barkana}, Rennan},
        title = "{The subtlety of Ly {\ensuremath{\alpha}} photons: changing the expected range of the 21-cm signal}",
      journal = {\mnras},
         year = 2021,
        month = oct,
       volume = {506},
       number = {4},
        pages = {5479-5493},
          doi = {10.1093/mnras/stab2089},
archivePrefix = {arXiv},
       eprint = {2101.01777},
 primaryClass = {astro-ph.CO},
       adsurl = {https://ui.adsabs.harvard.edu/abs/2021MNRAS.506.5479R}
}

@ARTICLE{2021RNAAS...5..126M,
       author = {{Meiksin}, Avery},
        title = "{Intergalactic Heating by Ly{\ensuremath{\alpha}} Photons Including Hyperfine Structure Corrections}",
      journal = {Research Notes of the American Astronomical Society},
         year = 2021,
        month = may,
       volume = {5},
       number = {5},
          eid = {126},
        pages = {126},
          doi = {10.3847/2515-5172/ac053d},
archivePrefix = {arXiv},
       eprint = {2105.14516},
 primaryClass = {astro-ph.CO},
       adsurl = {https://ui.adsabs.harvard.edu/abs/2021RNAAS...5..126M}
}

@ARTICLE{2022MNRAS.510.4992M,
       author = {{Mittal}, Shikhar and {Kulkarni}, Girish},
        title = "{Background of radio photons from primordial black holes}",
      journal = {\mnras},
         year = 2022,
        month = mar,
       volume = {510},
       number = {4},
        pages = {4992-4997},
          doi = {10.1093/mnras/stac005},
archivePrefix = {arXiv},
       eprint = {2110.11975},
 primaryClass = {astro-ph.CO},
       adsurl = {https://ui.adsabs.harvard.edu/abs/2022MNRAS.510.4992M}
}

@ARTICLE{2022MNRAS.511.3657M,
       author = {{Mu{\~n}oz}, Julian B. and {Qin}, Yuxiang and {Mesinger}, Andrei and {Murray}, Steven G. and {Greig}, Bradley and {Mason}, Charlotte},
        title = "{The impact of the first galaxies on cosmic dawn and reionization}",
      journal = {\mnras},
         year = 2022,
        month = apr,
       volume = {511},
       number = {3},
        pages = {3657-3681},
          doi = {10.1093/mnras/stac185},
archivePrefix = {arXiv},
       eprint = {2110.13919},
 primaryClass = {astro-ph.CO},
       adsurl = {https://ui.adsabs.harvard.edu/abs/2022MNRAS.511.3657M}
}

@ARTICLE{2022MNRAS.514.4433M,
       author = {{Magg}, Mattis and {Reis}, Itamar and {Fialkov}, Anastasia and {Barkana}, Rennan and {Klessen}, Ralf S. and {Glover}, Simon C.~O. and {Chen}, Li-Hsin and {Hartwig}, Tilman and {Schauer}, Anna T.~P.},
        title = "{Effect of the cosmological transition to metal-enriched star formation on the hydrogen 21-cm signal}",
      journal = {\mnras},
         year = 2022,
        month = aug,
       volume = {514},
       number = {3},
        pages = {4433-4449},
          doi = {10.1093/mnras/stac1664},
archivePrefix = {arXiv},
       eprint = {2110.15948},
 primaryClass = {astro-ph.CO},
       adsurl = {https://ui.adsabs.harvard.edu/abs/2022MNRAS.514.4433M}
}

@ARTICLE{2022MNRAS.516..841G,
       author = {{Gessey-Jones}, T. and {Sartorio}, N.~S. and {Fialkov}, A. and {Mirouh}, G.~M. and {Magg}, M. and {Izzard}, R.~G. and {de Lera Acedo}, E. and {Handley}, W.~J. and {Barkana}, R.},
        title = "{Impact of the primordial stellar initial mass function on the 21-cm signal}",
      journal = {\mnras},
         year = 2022,
        month = oct,
       volume = {516},
       number = {1},
        pages = {841-860},
          doi = {10.1093/mnras/stac2049},
archivePrefix = {arXiv},
       eprint = {2202.02099},
 primaryClass = {astro-ph.CO},
       adsurl = {https://ui.adsabs.harvard.edu/abs/2022MNRAS.516..841G}
}

@ARTICLE{2022MNRAS.517.2454A,
       author = {{Acharya}, Sandeep Kumar and {Dhandha}, Jiten and {Chluba}, Jens},
        title = "{Can accreting primordial black holes explain the excess radio background?}",
      journal = {\mnras},
         year = 2022,
        month = dec,
       volume = {517},
       number = {2},
        pages = {2454-2461},
          doi = {10.1093/mnras/stac2739},
archivePrefix = {arXiv},
       eprint = {2208.03816},
 primaryClass = {astro-ph.CO},
       adsurl = {https://ui.adsabs.harvard.edu/abs/2022MNRAS.517.2454A}
}

@ARTICLE{2022NatAs...6..607S,
       author = {{Singh}, Saurabh and {Jishnu}, Nambissan T. and {Subrahmanyan}, Ravi and {Udaya Shankar}, N. and {Girish}, B.~S. and {Raghunathan}, A. and {Somashekar}, R. and {Srivani}, K.~S. and {Sathyanarayana Rao}, Mayuri},
        title = "{On the detection of a cosmic dawn signal in the radio background}",
      journal = {Nature Astronomy},
         year = 2022,
        month = feb,
       volume = {6},
        pages = {607-617},
          doi = {10.1038/s41550-022-01610-5},
archivePrefix = {arXiv},
       eprint = {2112.06778},
 primaryClass = {astro-ph.CO},
       adsurl = {https://ui.adsabs.harvard.edu/abs/2022NatAs...6..607S}
}

@ARTICLE{2022NatAs...6.1332D,
       author = {{de Lera Acedo}, E. and {de Villiers}, D.~I.~L. and {Razavi-Ghods}, N. and {Handley}, W. and {Fialkov}, A. and {Magro}, A. and {Anstey}, D. and {Bevins}, H.~T.~J. and {Chiello}, R. and {Cumner}, J. and {Josaitis}, A.~T. and {Roque}, I.~L.~V. and {Sims}, P.~H. and {Scheutwinkel}, K.~H. and {Alexander}, P. and {Bernardi}, G. and {Carey}, S. and {Cavillot}, J. and {Croukamp}, W. and {Ely}, J.~A. and {Gessey-Jones}, T. and {Gueuning}, Q. and {Hills}, R. and {Kulkarni}, G. and {Maiolino}, R. and {Meerburg}, P.~D. and {Mittal}, S. and {Pritchard}, J.~R. and {Puchwein}, E. and {Saxena}, A. and {Shen}, E. and {Smirnov}, O. and {Spinelli}, M. and {Zarb-Adami}, K.},
        title = "{Author Correction: The REACH radiometer for detecting the 21-cm hydrogen signal from redshift z {\ensuremath{\approx}} 7.5-28}",
      journal = {Nature Astronomy},
         year = 2022,
        month = nov,
       volume = {6},
        pages = {1332-1332},
          doi = {10.1038/s41550-022-01817-6},
       adsurl = {https://ui.adsabs.harvard.edu/abs/2022NatAs...6.1332D}
}

@ARTICLE{2023ApJ...945..124H,
       author = {{HERA Collaboration} and {Abdurashidova}, Zara and {Adams}, Tyrone and {Aguirre}, James E. and {Alexander}, Paul and {Ali}, Zaki S. and {Baartman}, Rushelle and {Balfour}, Yanga and {Barkana}, Rennan and {Beardsley}, Adam P. and {Bernardi}, Gianni and {Billings}, Tashalee S. and {Bowman}, Judd D. and {Bradley}, Richard F. and {Breitman}, Daniela and {Bull}, Philip and {Burba}, Jacob and {Carey}, Steve and {Carilli}, Chris L. and {Cheng}, Carina and {Choudhuri}, Samir and {DeBoer}, David R. and {de Lera Acedo}, Eloy and {Dexter}, Matt and {Dillon}, Joshua S. and {Ely}, John and {Ewall-Wice}, Aaron and {Fagnoni}, Nicolas and {Fialkov}, Anastasia and {Fritz}, Randall and {Furlanetto}, Steven R. and {Gale-Sides}, Kingsley and {Garsden}, Hugh and {Glendenning}, Brian and {Gorce}, Ad{\'e}lie and {Gorthi}, Deepthi and {Greig}, Bradley and {Grobbelaar}, Jasper and {Halday}, Ziyaad and {Hazelton}, Bryna J. and {Heimersheim}, Stefan and {Hewitt}, Jacqueline N. and {Hickish}, Jack and {Jacobs}, Daniel C. and {Julius}, Austin and {Kern}, Nicholas S. and {Kerrigan}, Joshua and {Kittiwisit}, Piyanat and {Kohn}, Saul A. and {Kolopanis}, Matthew and {Lanman}, Adam and {La Plante}, Paul and {Lewis}, David and {Liu}, Adrian and {Loots}, Anita and {Ma}, Yin-Zhe and {MacMahon}, David H.~E. and {Malan}, Lourence and {Malgas}, Keith and {Malgas}, Cresshim and {Maree}, Matthys and {Marero}, Bradley and {Martinot}, Zachary E. and {McBride}, Lisa and {Mesinger}, Andrei and {Mirocha}, Jordan and {Molewa}, Mathakane and {Morales}, Miguel F. and {Mosiane}, Tshegofalang and {Mu{\~n}oz}, Julian B. and {Murray}, Steven G. and {Nagpal}, Vighnesh and {Neben}, Abraham R. and {Nikolic}, Bojan and {Nunhokee}, Chuneeta D. and {Nuwegeld}, Hans and {Parsons}, Aaron R. and {Pascua}, Robert and {Patra}, Nipanjana and {Pieterse}, Samantha and {Qin}, Yuxiang and {Razavi-Ghods}, Nima and {Robnett}, James and {Rosie}, Kathryn and {Santos}, Mario G. and {Sims}, Peter and {Singh}, Saurabh and {Smith}, Craig and {Swarts}, Hilton and {Tan}, Jianrong and {Thyagarajan}, Nithyanandan and {Wilensky}, Michael J. and {Williams}, Peter K.~G. and {van Wyngaarden}, Pieter and {Zheng}, Haoxuan},
        title = "{Improved Constraints on the 21 cm EoR Power Spectrum and the X-Ray Heating of the IGM with HERA Phase I Observations}",
      journal = {\apj},
         year = 2023,
        month = mar,
       volume = {945},
       number = {2},
          eid = {124},
        pages = {124},
          doi = {10.3847/1538-4357/acaf50},
archivePrefix = {arXiv},
       eprint = {2210.04912},
 primaryClass = {astro-ph.CO},
       adsurl = {https://ui.adsabs.harvard.edu/abs/2023ApJ...945..124H}
}

@ARTICLE{2023ApJ...955..115Z,
       author = {{Zhu}, Yongda and {Becker}, George D. and {Christenson}, Holly M. and {D'Aloisio}, Anson and {Bosman}, Sarah E.~I. and {Bakx}, Tom and {D'Odorico}, Valentina and {Bischetti}, Manuela and {Cain}, Christopher and {Davies}, Frederick B. and {Davies}, Rebecca L. and {Eilers}, Anna-Christina and {Fan}, Xiaohui and {Gaikwad}, Prakash and {Haehnelt}, Martin G. and {Keating}, Laura C. and {Kulkarni}, Girish and {Lai}, Samuel and {Ma}, Hai-Xia and {Mesinger}, Andrei and {Qin}, Yuxiang and {Satyavolu}, Sindhu and {Takeuchi}, Tsutomu T. and {Umehata}, Hideki and {Yang}, Jinyi},
        title = "{Probing Ultralate Reionization: Direct Measurements of the Mean Free Path over 5 < z < 6}",
      journal = {\apj},
         year = 2023,
        month = oct,
       volume = {955},
       number = {2},
          eid = {115},
        pages = {115},
          doi = {10.3847/1538-4357/aceef4},
archivePrefix = {arXiv},
       eprint = {2308.04614},
 primaryClass = {astro-ph.CO},
       adsurl = {https://ui.adsabs.harvard.edu/abs/2023ApJ...955..115Z}
}

@ARTICLE{2023MNRAS.523.1908A,
       author = {{Acharya}, Sandeep Kumar and {Cyr}, Bryce and {Chluba}, Jens},
        title = "{The role of soft photon injection and heating in 21 cm cosmology}",
      journal = {\mnras},
         year = 2023,
        month = aug,
       volume = {523},
       number = {2},
        pages = {1908-1918},
          doi = {10.1093/mnras/stad1540},
archivePrefix = {arXiv},
       eprint = {2303.17311},
 primaryClass = {astro-ph.CO},
       adsurl = {https://ui.adsabs.harvard.edu/abs/2023MNRAS.523.1908A}
}

@ARTICLE{2024ApJ...970L..25S,
       author = {{Sikder}, Sudipta and {Barkana}, Rennan and {Fialkov}, Anastasia},
        title = "{Constraining the Clustering and 21 cm Signature of Radio Galaxies at Cosmic Dawn}",
      journal = {\apjl},
         year = 2024,
        month = aug,
       volume = {970},
       number = {2},
          eid = {L25},
        pages = {L25},
          doi = {10.3847/2041-8213/ad5c5f},
archivePrefix = {arXiv},
       eprint = {2401.05865},
 primaryClass = {astro-ph.CO},
       adsurl = {https://ui.adsabs.harvard.edu/abs/2024ApJ...970L..25S}
}

@ARTICLE{2024MNRAS.529..519G,
       author = {{Gessey-Jones}, T. and {Pochinda}, S. and {Bevins}, H.~T.~J. and {Fialkov}, A. and {Handley}, W.~J. and {de Lera Acedo}, E. and {Singh}, S. and {Barkana}, R.},
        title = "{On the constraints on superconducting cosmic strings from 21-cm cosmology}",
      journal = {\mnras},
         year = 2024,
        month = mar,
       volume = {529},
       number = {1},
        pages = {519-536},
          doi = {10.1093/mnras/stae512},
archivePrefix = {arXiv},
       eprint = {2312.08828},
 primaryClass = {astro-ph.CO},
       adsurl = {https://ui.adsabs.harvard.edu/abs/2024MNRAS.529..519G}
}

@ARTICLE{2024MNRAS.534..738C,
       author = {{Cyr}, Bryce and {Acharya}, Sandeep Kumar and {Chluba}, Jens},
        title = "{Soft photon heating: a semi-analytic framework and applications to 21-cm cosmology}",
      journal = {\mnras},
         year = 2024,
        month = oct,
       volume = {534},
       number = {1},
        pages = {738-757},
          doi = {10.1093/mnras/stae2113},
archivePrefix = {arXiv},
       eprint = {2404.11743},
 primaryClass = {astro-ph.CO},
       adsurl = {https://ui.adsabs.harvard.edu/abs/2024MNRAS.534..738C}
}

@ARTICLE{2025A&A...698A.152C,
       author = {{Cang}, Junsong and {Mesinger}, Andrei and {Murray}, Steven G. and {Breitman}, Daniela and {Qin}, Yuxiang and {Trotta}, Roberto},
        title = "{The EDGES measurement disfavors an excess radio background during the cosmic dawn}",
      journal = {\aap},
         year = 2025,
        month = jun,
       volume = {698},
          eid = {A152},
        pages = {A152},
          doi = {10.1051/0004-6361/202452982},
archivePrefix = {arXiv},
       eprint = {2411.08134},
 primaryClass = {astro-ph.CO},
       adsurl = {https://ui.adsabs.harvard.edu/abs/2025A&A...698A.152C}
}

@ARTICLE{2025A&A...698A.186M,
       author = {{Mertens}, F.~G. and {Mevius}, M. and {Koopmans}, L.~V.~E. and {Offringa}, A.~R. and {Zaroubi}, S. and {Acharya}, A. and {Brackenhoff}, S.~A. and {Ceccotti}, E. and {Chapman}, E. and {Chege}, K. and {Ciardi}, B. and {Ghara}, R. and {Ghosh}, S. and {Giri}, S.~K. and {Hothi}, I. and {H{\"o}fer}, C. and {Iliev}, I.~T. and {Jeli{\'c}}, V. and {Ma}, Q. and {Mellema}, G. and {Munshi}, S. and {Pandey}, V.~N. and {Yatawatta}, S.},
        title = "{Deeper multi-redshift upper limits on the epoch of reionisation 21 cm signal power spectrum from LOFAR between z = 8.3 and z = 10.1}",
      journal = {\aap},
         year = 2025,
        month = jun,
       volume = {698},
          eid = {A186},
        pages = {A186},
          doi = {10.1051/0004-6361/202554158},
archivePrefix = {arXiv},
       eprint = {2503.05576},
 primaryClass = {astro-ph.CO},
       adsurl = {https://ui.adsabs.harvard.edu/abs/2025A&A...698A.186M}
}

@ARTICLE{2025ApJ...989...57N,
       author = {{Nunhokee}, C.~D. and {Null}, D. and {Trott}, C.~M. and {Barry}, N. and {Qin}, Y. and {Wayth}, R.~B. and {Line}, J.~L.~B. and {Jordan}, C.~H. and {Pindor}, B. and {Cook}, J.~H. and {Bowman}, J. and {Chokshi}, A. and {Ducharme}, J. and {Elder}, K. and {Guo}, Q. and {Hazelton}, B. and {Hidayat}, W. and {Ito}, T. and {Jacobs}, D. and {Jong}, E. and {Kolopanis}, M. and {Kunicki}, T. and {Lilleskov}, E. and {Morales}, M.~F. and {Pober}, J.~C. and {Selvaraj}, A. and {Shi}, R. and {Takahashi}, K. and {Tingay}, S.~J. and {Webster}, R.~L. and {Yoshiura}, S. and {Zheng}, Q.},
        title = "{Limits on the 21 cm Power Spectrum at z = 6.5─7.0 from Murchison Widefield Array Observations}",
      journal = {\apj},
         year = 2025,
        month = aug,
       volume = {989},
       number = {1},
          eid = {57},
        pages = {57},
          doi = {10.3847/1538-4357/adda45},
archivePrefix = {arXiv},
       eprint = {2505.09097},
 primaryClass = {astro-ph.CO},
       adsurl = {https://ui.adsabs.harvard.edu/abs/2025ApJ...989...57N}
}

@ARTICLE{2025MNRAS.541.3113L,
       author = {{Liu}, Boyuan and {Kessler}, Daniel and {Gessey-Jones}, Thomas and {Dhandha}, Jiten and {Fialkov}, Anastasia and {Sibony}, Yves and {Meynet}, Georges and {Bromm}, Volker and {Barkana}, Rennan},
        title = "{Effects of chemically homogeneous evolution of the first stars on the 21-cm signal and reionization}",
      journal = {\mnras},
         year = 2025,
        month = aug,
       volume = {541},
       number = {4},
        pages = {3113-3133},
          doi = {10.1093/mnras/staf1178},
archivePrefix = {arXiv},
       eprint = {2504.00535},
 primaryClass = {astro-ph.GA},
       adsurl = {https://ui.adsabs.harvard.edu/abs/2025MNRAS.541.3113L}
}

@ARTICLE{2025MNRAS.542.2292D,
       author = {{Dhandha}, Jiten and {Fialkov}, Anastasia and {Gessey-Jones}, Thomas and {Bevins}, Harry T.~J. and {Tacchella}, Sandro and {Pochinda}, Simon and {de Lera Acedo}, Eloy and {Singh}, Saurabh and {Barkana}, Rennan},
        title = "{Exploiting synergies between JWST and cosmic 21-cm observations to uncover star formation in the early Universe}",
      journal = {\mnras},
         year = 2025,
        month = sep,
       volume = {542},
       number = {3},
        pages = {2292-2322},
          doi = {10.1093/mnras/staf1359},
archivePrefix = {arXiv},
       eprint = {2503.21687},
 primaryClass = {astro-ph.GA},
       adsurl = {https://ui.adsabs.harvard.edu/abs/2025MNRAS.542.2292D}
}

@ARTICLE{2025NatAs...9.1268G,
       author = {{Gessey-Jones}, T. and {Sartorio}, N.~S. and {Bevins}, H.~T.~J. and {Fialkov}, A. and {Handley}, W.~J. and {de Lera Acedo}, E. and {Mirouh}, G.~M. and {Izzard}, R.~G. and {Barkana}, R.},
        title = "{Determination of the mass distribution of the first stars from the 21-cm signal}",
      journal = {Nature Astronomy},
         year = 2025,
        month = aug,
       volume = {9},
        pages = {1268-1279},
          doi = {10.1038/s41550-025-02575-x},
archivePrefix = {arXiv},
       eprint = {2502.18098},
 primaryClass = {astro-ph.CO},
       adsurl = {https://ui.adsabs.harvard.edu/abs/2025NatAs...9.1268G}
}

@ARTICLE{2026PASA...43...37N,
       author = {{Nelander}, Alexandra Paige and {Cain}, Christopher and {D'Silva}, Jordan and {Sims}, Peter and {Windhorst}, Rogier and {Bowman}, Judd},
        title = "{Can high-redshift AGN observed by JWST explain the EDGES absorption signal?}",
      journal = {\pasa},
         year = 2026,
        month = apr,
       volume = {43},
          eid = {e037},
        pages = {e037},
          doi = {10.1017/pasa.2025.10138},
archivePrefix = {arXiv},
       eprint = {2507.21230},
 primaryClass = {astro-ph.CO},
       adsurl = {https://ui.adsabs.harvard.edu/abs/2026PASA...43...37N}
}

@ARTICLE{2025MNRAS.542.2785M,
       author = {{Munshi}, S. and {Mertens}, F.~G. and {Chege}, J.~K. and {Koopmans}, L.~V.~E. and {Offringa}, A.~R. and {Semelin}, B. and {Barkana}, R. and {Dhandha}, J. and {Fialkov}, A. and {M{\'e}riot}, R. and et al.},
        title = "{Improved upper limits on the 21-cm signal power spectrum at z = 17.0 and z = 20.3 from an optimal field observed with NenuFAR}",
      journal = {\mnras},
         year = 2025,
        month = oct,
       volume = {542},
       number = {4},
        pages = {2785-2807},
          doi = {10.1093/mnras/staf1386},
archivePrefix = {arXiv},
       eprint = {2507.10533},
 primaryClass = {astro-ph.CO},
       adsurl = {https://scixplorer.org/abs/2025MNRAS.542.2785M}
}

@ARTICLE{2022NatAs...6.1473B,
       author = {{Bevins}, H.~T.~J. and {Fialkov}, A. and {de Lera Acedo}, E. and {Handley}, W.~J. and {Singh}, S. and {Subrahmanyan}, R. and {Barkana}, R.},
        title = "{Astrophysical constraints from the SARAS 3 non-detection of the cosmic dawn sky-averaged 21-cm signal}",
      journal = {Nature Astronomy},
         year = 2022,
        month = dec,
       volume = {6},
        pages = {1473-1483},
          doi = {10.1038/s41550-022-01825-6},
archivePrefix = {arXiv},
       eprint = {2212.00464},
 primaryClass = {astro-ph.CO},
       adsurl = {https://scixplorer.org/abs/2022NatAs...6.1473B}
}

@ARTICLE{2026ApJ...998...33A,
       author = {{Abdurashidova}, Zuhra and {Adams}, Tyrone and {Aguirre}, James E. and {Baartman}, Rushelle and {Barkana}, Rennan and {Berkhout}, Lindsay M. and {Bernardi}, Gianni and {Billings}, Tashalee S. and {Bizarria}, Bruno B. and {Bowman}, Judd D. and et al.},
        title = "{First Results from HERA Phase II}",
      journal = {\apj},
         year = 2026,
        month = feb,
       volume = {998},
       number = {1},
          eid = {33},
        pages = {33},
          doi = {10.3847/1538-4357/ae2d54},
archivePrefix = {arXiv},
       eprint = {2511.21289},
 primaryClass = {astro-ph.CO},
       adsurl = {https://scixplorer.org/abs/2026ApJ...998...33A}
}

@ARTICLE{2014MNRAS.443..678P,
       author = {{Pacucci}, Fabio and {Mesinger}, Andrei and {Mineo}, Stefano and {Ferrara}, Andrea},
        title = "{The X-ray spectra of the first galaxies: 21 cm signatures}",
      journal = {\mnras},
         year = 2014,
        month = sep,
       volume = {443},
       number = {1},
        pages = {678-686},
          doi = {10.1093/mnras/stu1240},
archivePrefix = {arXiv},
       eprint = {1403.6125},
 primaryClass = {astro-ph.CO},
       adsurl = {https://scixplorer.org/abs/2014MNRAS.443..678P}
}

@ARTICLE{2013MNRAS.434..352C,
       author = {{Chluba}, J.},
        title = "{Green's function of the cosmological thermalization problem}",
      journal = {\mnras},
         year = 2013,
        month = sep,
       volume = {434},
       number = {1},
        pages = {352-357},
          doi = {10.1093/mnras/stt1025},
archivePrefix = {arXiv},
       eprint = {1304.6120},
 primaryClass = {astro-ph.CO},
       adsurl = {https://scixplorer.org/abs/2013MNRAS.434..352C}
}

@ARTICLE{2020MNRAS.498.4178M,
       author = {{Mondal}, R. and {Fialkov}, A. and {Fling}, C. and {Iliev}, I.~T. and {Barkana}, R. and {Ciardi}, B. and {Mellema}, G. and {Zaroubi}, S. and {Koopmans}, L.~V.~E. and {Mertens}, F.~G. and et al.},
        title = "{Tight constraints on the excess radio background at z = 9.1 from LOFAR}",
      journal = {\mnras},
         year = 2020,
        month = nov,
       volume = {498},
       number = {3},
        pages = {4178-4191},
          doi = {10.1093/mnras/staa2422},
archivePrefix = {arXiv},
       eprint = {2004.00678},
 primaryClass = {astro-ph.CO},
       adsurl = {https://scixplorer.org/abs/2020MNRAS.498.4178M}
}

@ARTICLE{2015MNRAS.454.4182C,
       author = {{Chluba}, Jens},
        title = "{Green's function of the cosmological thermalization problem - II. Effect of photon injection and constraints}",
      journal = {\mnras},
         year = 2015,
        month = dec,
       volume = {454},
       number = {4},
        pages = {4182-4196},
          doi = {10.1093/mnras/stv2243},
archivePrefix = {arXiv},
       eprint = {1506.06582},
 primaryClass = {astro-ph.CO},
       adsurl = {https://scixplorer.org/abs/2015MNRAS.454.4182C}
}



\appendix


    \bsp	
\label{lastpage}
\end{document}